\documentclass[oneside]{amsart}
\pdfoutput=1

\usepackage[T1]{fontenc}
\usepackage{lmodern}
\usepackage{tikz,tikz-3dplot}
\usepackage{upquote}
\usepackage{fancyvrb}
\usepackage{embedfile}
\usepackage[hidelinks]{hyperref}
\usetikzlibrary{positioning,arrows.meta,decorations.pathreplacing,decorations.pathmorphing,decorations.markings,intersections}
\tikzset{li/.style={line width=1pt}}

\makeatletter
 \tikzoption{canvas is plane}[]{\@setOxy#1}
 \def\@setOxy O(#1,#2,#3)x(#4,#5,#6)y(#7,#8,#9)%
   {\def\tikz@plane@origin{\pgfpointxyz{#1}{#2}{#3}}%
    \def\tikz@plane@x{\pgfpointxyz{#4}{#5}{#6}}%
    \def\tikz@plane@y{\pgfpointxyz{#7}{#8}{#9}}%
    \tikz@canvas@is@plane
   }
\makeatother

\usepackage{graphicx,amssymb,amsfonts,amsmath,amsthm,newlfont}

\newcommand{\QQ}{{\mathbb Q}}
\newcommand{\RR}{{\mathbb R}}

\newcommand{\ZZ}{{\mathbb Z}}
\newcommand{\ee}{\mathrm{e}}

\newcommand{\dd}{\mathrm{d}}

\newcommand{\num}{\mathrm{num}}
\newcommand{\denom}{\mathrm{denom}}
\newcommand{\supp}{\mathrm{supp}}
\theoremstyle{plain}
\newtheorem{thm}{Theorem}

\newtheorem{ex}[thm]{Example}

\title{Singular parametric integration}
\date{}
\author{Oliver Schnetz}
\address{Oliver Schnetz\\
II. Institut f\"ur Theoretische Physik, University of Hamburg, Luruper Chaussee 149, 22761 Hamburg, Germany
and
Mathematical Institute, University of Oxford, Andrew Wiles Building, Radcliffe Observatory Quarter (550), Woodstock Road, Oxford OX2 6GG, UK}
\email{schnetz@mi.uni-erlangen.de}

\begin{document}

\begin{abstract}
Parametric integration was introduced by F. Brown in 2009 and implemented as {\tt HyperInt} by E. Panzer in 2015 as a generic tool to perform hyperlogarithmic integration.
In the context of dimensional regularization in Quantum Field Theory, the method requires an expansion in the regulator $\epsilon$ that in the singular case
(where the integral has a pole at $\epsilon=0$) cannot directly be done in the integrand. The standard methods to handle expansions are integration by parts
or using a subtraction scheme which both lead to an increase of complexity. We show how to bypass this problem, so that integrals with logarithmic and nonlogarithmic
singularities can be calculated with the same efficiency as regular integrals. Our method has two variants, fibration and facet reduction, which we demonstrate in many examples.
For the massless planar onshell ladder box, we confirm V. Smirnov's results at two and three loops. The appendix contains a complete listing of a Maple implementation
of the fibration and the facet regularization methods.
\end{abstract}
\maketitle

%%%%%%%%%%%%%%%%%%%%%%%%%%%%%%%%%%%%%%%%%%%%%%%%%%%%%%%%%%%%%%%%%%%%%%%%%%%%%%%%%%%%%%%%%%%%%%%%%%%%%%%%%%
\section{Introduction}\label{sectintro}
Parametric integration was introduced by F. Brown in 2009 as a generic tool to perform hyperlogarithmic integrations \cite{BInt}.
The first implementation of the method is the Maple package {\tt HyperInt} by E. Panzer \cite{HyperInt}.
Although E. Panzer mostly stopped the development of {\tt HyperInt} after the initial publication, this implementation has been successfully used for many calculations
in Quantum Field Theory (QFT). One year after the release of {\tt HyperInt}, C. Bogner published an independent implementation of parametric integration that was
aimed more at mathematics \cite{BogInt}.

Recently, parametric integration has seen a revival by several independent implementations ({\tt HyperFORM} \cite{HyperFORM,HyperFORMPoS}, AI-clones
{\tt HyperIntica, HyperFLINT} \cite{subtrop}, {\tt rs-HyperInt} \cite{QFTints}). With the new improved versions, it became evident that the potential
of parametric integration goes far beyond the early implementations.

In this article, we assume that the domain of integration is over the positive real numbers for all integration variables which is the natural setup for
Feynman integrals in Schwinger parameters. The results can be generalized to all integration domains or, alternatively, the integration domain can be mapped
to $\RR_+^n=(0,\infty)^n$. Feynman parameters (e.g.) are classically integrated over the positive coordinate simplex.
This is equivalent to setting one parameter to 1 while integrating
all other variables from $0$ to $\infty$. Both integration domains are different affine sheets of the projective positive coordinate simplex.

We also assume that singularities can only arise from the boundary of the integration domain. This is the case when the integrand is positive on $\RR_+^n$;
however, we allow the integrand to have a numerator polynomial with alternating signs. In parametric Feynman integrals, positivity is guaranteed in Euclidean space-time.
Because parametric integration leads to exact, analytic results in terms of invariants, it is possible to translate to Minkowski metric by analytic continuation.
The only obstacle is to identify the correct sheet on which the continuation has to be evaluated.

Parametric integration is limited to integrands that are given by rational functions (or more generally hyperlogarithms (Goncharov polylogs))
subject to the further condition of linear reducibility. This linearity condition
ensures that during the integration process one stays in the function space of hyperlogarithms \cite{BInt}.

Feynman integrals typically require a regularization because the naive integral is divergent. Regularization leads via renormalization to important physical phenomena
like the energy dependence of the coupling (the running coupling constant) \cite{IZ}. In most QFT calculations, one uses dimensional regularization where the
space-time dimension $d$ is formally shifted away from an integer value ($d\mapsto d-2\epsilon$). The dimension enters the parametric integrand as an exponent so that in this
setup noninteger dimensions are well-defined. After regularization, however, the integrand is no longer rational. An expansion in $\epsilon$
retrieves a rational integrand together with logarithmic factors that are consistent with parametric integration. If, however, the regulator $\epsilon$ was
introduced to regularize an otherwise singular integral, the expansion in $\epsilon$ leads back to divergent integrals. The integral typically acquires
a pole in $\epsilon$ upon integration that cannot be obtained by an expansion in the integrand.

A minimal example of an integral of this kind (not related to QFT) is
\begin{equation}\label{I0}
\int_0^\infty \frac{x^{-1+\epsilon}}{x+1}\mathrm{d}x=\frac{\pi}{\sin(\epsilon\pi)}=\frac1\epsilon+\frac{\pi^2}6\epsilon+\frac{7\pi^4}{360}\epsilon^3+O(\epsilon^5).
\end{equation}
A naive expansion in $\epsilon$ leads to
\begin{equation}\label{I1}
\int_0^\infty \frac{1+\epsilon\log(x)+\frac{(\epsilon\log(x))^2}2+\ldots}{x(x+1)}\mathrm{d}x
\end{equation}
with a logarithmic divergence at $x=0$.

The integrand needs a regularization procedure before expansion.
The classic solution to regularization of the integrand goes back to L. Nilsson and M. Passare who used integration by parts (IBP) in a very general context \cite{NP}.
To demonstrate the method, we generalize the above example to
\begin{equation}\label{Idef}
I=\int_0^\infty x^{-1+a\epsilon}f(x)\mathrm{d}x,
\end{equation}
where $a\in\RR$ and $f$ is a positive function that is analytic at $x=0$. Moreover, (for simplicity) we assume that $f$ falls off fast enough for
convergence at $\infty$ in the limit $\epsilon\to0$. Regularization by IBP yields
\begin{equation}\label{Ireg}
I=\frac{x^{a\epsilon}f(x)}{a\epsilon}\Big|_0^\infty-\frac1{a\epsilon}\int_0^\infty x^{a\epsilon}f(x)'\mathrm{d}x.
\end{equation}
We choose $\epsilon$ such that $a\epsilon>0$, so that the first term on the right hand side vanishes.
The second term has a prefactor that creates a pole in $\epsilon$. Because $f$ is regular at $x=0$, the integrand is safe to expand at $\epsilon=0$.
If $f$ is rational (or hyperlogarithmic), the integrals in the expansion can be calculated. Because of the prefactor pole, one has to
be careful to expand the integrand to one extra order in $\epsilon$.

In the initial example \eqref{I0}, this gives
\begin{equation}
\int_0^\infty \frac{x^{-1+\epsilon}}{x+1}\mathrm{d}x=\frac1\epsilon\int_0^\infty \frac{x^{\epsilon}}{(x+1)^2}\mathrm{d}x.
\end{equation}

Regularization by IBP is implemented in {\tt HyperInt}. It is ideal for simple examples and for proving general theorems.
In principle, it can be iterated to regularize integrands with more complicated singularities in any number of variables. In practice, however,
multiple IBPs quickly lead to unwieldy integrands that make parametric integration impossible.

An alternative approach to regularization of the integrand is by subtraction of singularities. This method is successfully employed in {\tt SubTropica} \cite{subtrop}.
It is more efficient than IBP but also leads to complicated structures and may require residual IBPs in some setups.

Here, we pursue a different approach that does not lead to significant extra complexity and that can be used easily in complicated integrals.
The idea is not to regularize the integrand but to regularize integration such that the integral of the naive expansion is defined. The missing poles in $\epsilon$
are restored by a sum of surface integrals where each pole order in $\epsilon$ reduces the dimension of the integral by one.

A suitable regularization of integrals has been defined and studied in pure mathematics by P. Deligne as integrals with tangential base point \cite{Deligne}.
In our context, it suffices to use the rule
\begin{equation}\label{reg}
\lim_{x\to0,{\mathrm{reg}}}x^n(\log(x))^m=\lim_{x\to\infty,{\mathrm{reg}}}x^n(\log(x))^m=\delta_{n,0}\delta_{m,0}.
\end{equation}
In the limits $x\to0,\infty$ we only keep the constant coefficient of the corresponding log-Laurent expansion.
A slightly more detailed discussion of this regularization prescription is in Chapter III A of \cite{HyperFORM}.

In fact, the tangential base point regularization of integrals is an intrinsic ingredient of parametric integration. This comes from the fact that parametric
integration splits the integral into individual summands that can have singularities. Only after summing up all terms, the singularities cancel.
The simplest and quickest way to handle this situation is to use \eqref{reg} and ignore the spurious singularities in individual terms. Alternatively
one can carry them along and check if they cancel in the end. In either way, one calculates the log-Laurent expansions at boundary points
instead of stopping the integration because of a singularity. This feature of parametric integration can be used to calculate the naive expansion in $\epsilon$.
The $O(\epsilon^0)$ term in \eqref{I1} is e.g.\
\begin{equation}
\int_0^\infty \frac{1}{x(x+1)}\mathrm{d}x=\log\Big(\frac{x}{x+1}\Big)\Big|_0^\infty=-\lim_{x\to0,{\mathrm{reg}}}\log(x)=0
\end{equation}
reproducing the vanishing $O(\epsilon^0)$ term on the right hand side of \eqref{I0}. Higher order terms in $\epsilon$ give the full right hand side except for the
pole term $1/\epsilon$. We show in the more general context of \eqref{Idef} that this is not a coincidence. The regularization \eqref{reg} is consistent with IBP as IBP holds
for all terms of a log-Laurent expansion, so in particular for the constant coefficient. Because the right hand side of \eqref{Ireg} is regular, we can replace the integral
by the regularized integral, where we assume that the integrand is expanded in $\epsilon$ before integration.
Undoing IBP leads back to the original integrand,
\begin{equation}\label{Ireg2}
-\frac1{a\epsilon}\int_{0,{\mathrm{reg}}}^\infty x^{a\epsilon}f(x)'\mathrm{d}x=-\frac{x^{a\epsilon}f(x)}{a\epsilon}\Big|_{0,{\mathrm{reg}}}^\infty+
\int_{0,{\mathrm{reg}}}^\infty x^{-1+a\epsilon}f(x)\mathrm{d}x.
\end{equation}
The surface term vanishes at $\infty$. At $0$ we have to expand in $\epsilon$ before we apply \eqref{reg}. This gives
\begin{equation}
-\frac{x^{a\epsilon}f(x)}{a\epsilon}\Big|_{0,{\mathrm{reg}}}^\infty=\frac{\ee^{a\epsilon\log x}f(x)}{a\epsilon}\Big|_{x=0,{\mathrm{reg}}}=
\frac{\sum_{k=0}^\infty\frac{(a\epsilon\log 0_{\mathrm{reg}})^k}{k!}f(0)}{a\epsilon}.
\end{equation}
In the sum, the term $k=0$ survives yielding
\begin{equation}\label{Ireg3}
I=I_{\mathrm{reg}}+\frac{f(0)}{a\epsilon}.
\end{equation}
In the example \eqref{I0}, we have $f(x)=1/(x+1)$ and $a=1$ so that the surface term gives the missing pole term $1/\epsilon$.

The regularization method generalizes to higher order singularities (only replacing $f(0)$ by $f(0)_{\mathrm{reg}}$ if $f$ has a pole at $x=0$) and to singularities at $\infty$.
It also generalizes to complicated singularity structures in higher dimensions where one obtains a list of surface terms which are related to the shape of the Newton polytope
of the integrand. By iteration of the one-dimensional result, in higher dimensions the surface terms have increasing pole orders in $\epsilon$. With each pole order,
the dimension of the integral reduces by one while the expansion requires an extra order in $\epsilon$. Both effects balance in a way that typically
the correction terms are easier to calculate than the naive expansion. In cases with many singularities, however, the number of correction terms can be large,
so that they may consume the majority of the computation time. Individual surface terms can be calculated independently which makes parallel execution fully efficient.

The article is organized as follows.
In Sect.\ \ref{sect1dim} we handle the one dimensional case in full generality. In Sect.\ \ref{sectex} we compile a list of examples of higher dimensional
integrals that are used to explain the method in the subsequent sections. A quick look at these examples gives the reader an impression of the type of
integrals that is addressed in this article.
Section \ref{sectNewt} introduces the Newton polytope and its connection to singular expansions.
The actual calculation of the examples is in the subsequent sections that handle the fibration method (Sect.\ \ref{sectfib}) and the facet method (Sect.\ \ref{sectfacet}).
Both approaches are independent but typically lead to a similar or identical list of correction terms. The fibration method is technically simple and fully general but may lead to
time consuming calculations in complex situations. The facet method is mathematically more demanding but gives the surface terms with a minimum of
computational effort. In very singular cases, the facet method as presented in Sect.\ \ref{sectfacet} needs a refinement (a simplicial splitting of cones).
Alternatively, one can always resort to the fibration method. In the appendix we list a Maple program that calculates the surface terms with both methods
via the commands {\tt ParamListFibration} and {\tt ParamListFacet}. Integration is done by {\tt ParamIntegrate} using {\tt HyperInt} as integration tool.

In a recent version of tropical subtraction, G. Salvatori proves an `undamped formula',
Eq.\ (28) in \cite{Salv}, that is equivalent to our facet formula for logarithmically divergent Euler integrals.
This article extends this result to nonlogarithmic singularities, with a proof for normal setups and a general proof in \cite{Claude}.

The aim of this article is to give a human reader an accessible approach to the ideas and results of singular parametric integration.
The article was written without the help of artificial intelligence (AI); for the final proofreading
we used Anthropic's Claude. Claude also extended the author's Maple program. The version printed in the appendix is Claude's and
implements the facet method without restrictions; the author's original version is in the ancillary files. Claude also wrote a
complete proof of the general, unrestricted facet formula, which is in the ancillary files \cite{Claude}.

In \cite{QFTints}, the results of this article were combined with a massive speedup of {\tt HyperInt} in its AI-aided clone {\tt rs-HyperInt}
for landmark calculations in perturbative QFT such as the massless onshell box ladders to loop orders five in the planar and four in the nonplanar case.

%%%%%%%%%%%%%%%%%%%%%%%%%%%%%%%%%%%%%%%%%%%%%%%%%%%%%%%%%%%%%%%%%%%%%%%%%%%%%%%%%%%%%%%%%%%%%%%%%%%%%%%%%%
\section*{Acknowledgements}
I am grateful to A. von Manteuffel for urging me to write this article. Many thanks also to L. Cesinger and T. Porsche for testing my algorithms on numerous examples.
This work is funded by DFG Grant SCHN 1240/3-1, ERC Advanced Grant 101095857 {\it Conformal-EIC} and 
the European Union (ERC Synergy Grant MaScAmp 101167287). Views and opinions expressed are those of the author only and do not necessarily reflect those of the European
Union or the European Research Council. Neither the European Union nor the granting authority can be held responsible for them. 

%%%%%%%%%%%%%%%%%%%%%%%%%%%%%%%%%%%%%%%%%%%%%%%%%%%%%%%%%%%%%%%%%%%%%%%%%%%%%%%%%%%%%%%%%%%%%%%%%%%%%%%%%%
\section{One dimension}\label{sect1dim}
The case of a logarithmic divergence at 0 was handled in the introduction; see \eqref{Ireg3}.
In case that $f(x)$ has a pole at 0, the integral \eqref{Idef} has a higher order singularity at 0.
Integrals with such higher order singularities are notoriously hard to calculate with classical methods because one needs multiple IBPs or subtractions to regularize them.
In our case, the result remains the same, with $f(0)$ replaced by its regularized limit,
\begin{equation}\label{Ireg4}
I=I_{\mathrm{reg}}+\frac{f(0)_{\mathrm{reg}}}{a\epsilon}.
\end{equation}
There exist two independent instructive ways to show this. One can use IBP to reduce the pole order. Thereafter, the result can be inferred by induction.
If
\begin{equation}\label{Ireg5}
f(x)=\sum_{k=-n}^\infty c_kx^k=\frac{g(x)}{x^n},\quad g(0)=a_{-n}\neq0
\end{equation}
has a pole of order $n$, integrating $x^{-1-n+a\epsilon}$ reduces the order of the pole. We obtain
\begin{equation}\label{Ireg6}
I=-\frac1{-n+a\epsilon}\int_0^\infty x^{-n+a\epsilon}g(x)'\mathrm{d}x.
\end{equation}
By induction,
\begin{equation}\label{Ireg7}
I=-\frac1{-n+a\epsilon}\Big(\int_{0,{\mathrm{reg}}}^\infty x^{-n+a\epsilon}g(x)'\mathrm{d}x+\frac1{a\epsilon}\lim_{x\to0,{\mathrm{reg}}}\frac{g(x)'}{x^{n-1}}\Big).
\end{equation}
With the expansion \eqref{Ireg5}, we obtain the value $nc_0/a\epsilon$ for the second term in the bracket. In the first term, we undo IBP to obtain
\begin{equation}\label{Ireg8}
I=-\frac1{-n+a\epsilon}\Big(x^{-n+a\epsilon}g(x)\Big|_{0,{\mathrm{reg}}}^\infty-(-n+a\epsilon)I_{\mathrm{reg}}+\frac{nc_0}{a\epsilon}\Big).
\end{equation}
In the second surface term, only the limit $x\to0$ is nontrivial. The expansion in $\epsilon$ is zero except for the constant term, yielding
$-\lim_{x\to0,{\mathrm{reg}}}\frac{g(x)}{x^n}=-c_0$. Both surface terms combine to give \eqref{Ireg4}.

Alternatively, we subtract and add the singular expansion of $f$. To avoid introducing singularities at $\infty$, we multiply the expansion with the step
function $\theta(1-x)$ that is 1 for $x<1$ and 0 for $x>1$. We obtain

\begin{equation}\label{Ireg9}
I=\int_0^\infty x^{-1+a\epsilon}\Big(f(x)-\theta(1-x)\sum_{k=-n}^0 c_kx^k\Big)\mathrm{d}x+\int_0^1\sum_{k=-n}^0 c_kx^{k-1+a\epsilon}\mathrm{d}x.
\end{equation}
The first integral on the right hand side is regular, so that we can interpret it as regularized integral without change.
The second integral is regular for $a\epsilon>-k$ yielding $\sum_{k=-n}^0c_k/(k+a\epsilon)$. Linearity of the regularized integral leads to
\begin{equation}\label{Ireg10}
I=I_{\mathrm{reg}}-\sum_{k=-n}^0c_k\int_{0,{\mathrm{reg}}}^1x^{k-1+a\epsilon}\mathrm{d}x+\sum_{k=-n}^0\frac{c_k}{k+a\epsilon}.
\end{equation}
For $k<0$, the integral in the middle term vanishes at the lower bound (see \eqref{reg}), cancelling the corresponding terms in the second sum.
For $k=0$, we have $\int_{0,{\mathrm{reg}}}^1x^{-1+a\epsilon}\mathrm{d}x=0$ and the term $k=0$ survives in the second sum yielding \eqref{Ireg4}.

By inversion $x\mapsto1/x$, we get the same result with a minus sign for a singularity at $\infty$. If, more generally,
\begin{equation}\label{Ireg11}
I=\int_0^\infty F(x,\epsilon)\mathrm{d}x,\quad F(x,\epsilon)=x^{-1+a\epsilon}f(x)+x^{-1+b\epsilon}g(x),
\end{equation}
with $f(\infty)=0$, $g(0)=0$ such that the expansions are regular at $\infty$ for the first term and at $0$ for the second term, then
\begin{equation}\label{Ireg12}
I=I_{\mathrm{reg}}+\frac{f(0)_{\mathrm{reg}}}{a\epsilon}-\frac{g(\infty)_{\mathrm{reg}}}{b\epsilon}.
\end{equation}
The most general situation is that there exist several scalings $a=a_1,a_2,\ldots$ for singular expansions at $0$ and $b=b_1,b_2,\ldots$ at $\infty$.
In this situation, the result \eqref{Ireg12} extends by linearity.

We formulate this general setup in a language that generalizes to higher dimensions.
We consider the scaling behavior of the differential form $\omega(x,\epsilon)=F(x,\epsilon)\mathrm{d}x$ at $x=0$ and at $x=\infty$. To do so, we fix $\rho\in\RR$ and substitute
$x\mapsto\lambda^\rho x$ in $\omega$. The form $\omega$ has the scaling $\sigma(\rho,\epsilon)$ if its asymptotic behavior at $\lambda\to0^+$ is
\begin{equation}\label{scale}
\omega(\lambda^\rho x,\epsilon)=\lambda^\rho F(\lambda^\rho x,\epsilon)\mathrm{d}x=\lambda^{\sigma(\rho,\epsilon)}f(x,\epsilon,\lambda)\mathrm{d}x+R(x,\epsilon,\lambda)\mathrm{d}x,
\end{equation}
where $f(x,\epsilon,\lambda)$ is analytic at $\lambda=0$ with $f(x,\epsilon,0)\neq0$.
The remainder term $R(x,\epsilon,\lambda)\mathrm{d}x$ collects terms in $\omega$ whose scaling differs from
$\sigma(\rho,\epsilon)$. If $\rho>0$, we probe the scaling at $x=0$, if $\rho<0$ we probe at $x=\infty$.

We only consider the case where
\begin{equation}\label{scale1}
\sigma(\rho,\epsilon)=\sigma(\rho,0)+\rho_0(\rho)\epsilon
\end{equation}
is linear in $\epsilon$. For full generality, we can allow $\rho_0$ to have an $\epsilon$-dependence $\rho_0(\rho,\epsilon)$ with $\rho_0(\rho,0)\neq0$.
If $\sigma(\rho,0)\leq0$, the expansion at $\epsilon=0$ is singular at $x=0$ or $x=\infty$, with degree of divergence $-\sigma(\rho,0)/|\rho|$.

The surface terms in \eqref{Ireg12} do not explicitly depend on the degree of divergence. The only input from $\sigma(\rho,\epsilon)$ is the coefficient $\rho_0$
that corresponds to the scalings $a$ or $b$. For the facet method, we collect $\rho_0$ and $\rho=\rho_1$ to a two-dimensional vector.
Scaling $\rho$ by a positive multiple $\alpha$, $\rho\mapsto\alpha\rho$ maps $\sigma(\rho,\epsilon)$ to $\alpha\sigma(\rho,\epsilon)$,
so that $(\rho_0,\rho_1)$ corresponds to a direction (a ray or one-dimensional cone) in $\RR^2$.
While the length of $(\rho_0,\rho)$ is insignificant, the orientation codes whether we probe at $0$ or at $\infty$.
In one dimension, it is natural to restrict $\rho$ to $\pm1$. In higher dimensions, we fix an integration order $x_1,\ldots,x_n$ and scale the integration variables by $x_i\mapsto\lambda^{\rho_i}x_i$. The most natural way to normalize the vector $\rho=(\rho_1,\ldots,\rho_n)$ is to impose that its last nonzero entry is $\pm1$.
In the following, we prefer to keep $\rho$ homogeneous, not imposing a normalization.

We are only interested in singular scaling directions which we collect, augmented by the scaling coefficients, to the set
\begin{equation}\label{Sigma}
P=\{(\rho_{i0},\rho_{i1})/{\RR_+}, \sigma(\rho_{i1},0)\leq0\}.
\end{equation}
Note that $\rho_{i0}$ is uniquely determined by the integrand $F(x,\epsilon)$ and the scaling exponents $\rho_{i1}$.

The set $P$ is finite in one dimension but typically infinite in higher dimensions.
We will see that elements in $P$ that are not normals of the Newton polytope of $F$ (see Sect.\ \ref{sectNewt}) can be ignored for regularization. The restriction to 
facet normals makes $P$ finite. We will arbitrarily order the set $P$ and consider $P$ as a $|P|\times(n+1)$ rectangular matrix with entries $\rho_{ij}$.

For each $(\rho_{i0},\rho_{i1})\in P$, we define the 0 form $\omega^i$ as the $\lambda^{\rho_{i0}\epsilon}\mathrm{d}x$ coefficient of
$\omega(\lambda^{\rho_{i1}}x,\epsilon)$ evaluated at $x=1$ and $\lambda=0$ (as regularized limit). With the notation of \eqref{scale}, we have
\begin{equation}\label{F_s}
\omega^i=\lambda^{\sigma(\rho_{i1},0)}f(x,\epsilon,\lambda)|_{x=1,\lambda=0,{\mathrm{reg}}}.
\end{equation}
So, we project onto the part of $\omega(\lambda^{\rho_{i1}}x,\epsilon)$ that scales like $\lambda^{\rho_{i0}\epsilon}\mathrm{d}x$.
Thereafter, we set $x=1$ and take the regularized limit $\lambda=0$. Note that the regularized limit $\lambda\to0$ is unaffected by $\rho_{i1}\mapsto\alpha\rho_{i1}$
because the projection onto the constant coefficient in $\lambda$ is well-defined under $\lambda\mapsto\lambda^\alpha$.

The integral $I$ is regularized as
\begin{equation}\label{Ireg13}
I=I_{\mathrm{reg}}+\sum_{i=1}^{|P|}\frac{|\rho_{i1}|\omega^i}{\rho_{i0}\epsilon}.
\end{equation}

Going back to the example \eqref{I0} in the introduction, we obtain
\begin{equation}\label{I0rho}
\omega(\lambda^\rho x,\epsilon)=\frac{\lambda^{\rho\epsilon} x^{-1+\epsilon}}{\lambda^\rho x+1}\mathrm{d}x
\end{equation}
leading to
\begin{equation}\label{I0F_s}
P=\{(\rho,\rho)\},\quad\omega^1=\frac{x^{-1+\epsilon}}{\lambda^\rho x+1}\Big|_{x=1,\lambda=0}=1.
\end{equation}
Because $(\rho,\rho)=\rho(1,1)$, we can set $\rho=1$ with the same result.
In \eqref{Ireg12}, we have $P=\{(a,1),(-b,-1)\}$ and $\omega^1=f(0)_{\mathrm{reg}}$, $\omega^2=g(\infty)_{\mathrm{reg}}$.

In $n$ dimensions, $\omega^i=\omega^i(x,\epsilon)$ becomes an $n-1$ form associated to the facet of the Newton polytope of $F$ with inner normal vector
$(\rho_{i1},\ldots,\rho_{in})$.

%%%%%%%%%%%%%%%%%%%%%%%%%%%%%%%%%%%%%%%%%%%%%%%%%%%%%%%%%%%%%%%%%%%%%%%%%%%%%%%%%%%%%%%%%%%%%%%%%%%%%%%%%%
\section{Examples}\label{sectex}
Before we work through the more complex situation in higher dimensions, we list all examples that will be considered in this article. Most examples are mathematical
with no connection to QFT. The exception is the planar massless onshell box ladder in Ex.\ \ref{exbox}. Example \ref{exHepp} has been suggested by E. Panzer \cite{HeppInt}.
It connects QFT with combinatorics and number theory via an integral that has a highly singular structure. We use it to demonstrate the validity of the method
in an extreme setup.

The integration form in each example leads to a facet reduced version of the set $P$ (`facets', see Sect.\ \ref{sectNewt}).
The first entries are the full scaling weights $\sigma(\rho,\epsilon)$ normalized such that $-\sigma(\rho,0)$ equals the degree of divergence.
Integration is over the sequence $x_1,x_2,\ldots$ while $t_1,t_2,\ldots$ are parameters and $a_1,a_2,\ldots$ are scaling coefficients.
Upon integration, the $t_i$ become letters of the hyperlogarithms in the result. To obtain a unique answer, one needs to convert the result into a fibration basis
with respect to the $t_i$ \cite{HyperInt}. The coefficients of the hyperlogarithms are rational functions in the $a_i$ and $t_i$.
Individual hyperlogarithms do not depend on the $a_i$.

\begin{ex}\label{ex1}
This example is the simplest case where singularities overlap. In the limit $a_1=0$, it shows the need for regularization in the fibration method
(see main text after Ex.\ \ref{ex1fib}). The result is in \eqref{ex1fib3}.
\begin{align}\label{eqex1}
\omega_1=&\;\frac{(x_1+t_1x_2)^{-1+a_1\epsilon}x_2^{-1+a_2\epsilon}}{(x_1+1)(x_2+1)}\mathrm{d}x_1\wedge\mathrm{d}x_2,\nonumber\\
\text{facets:}&\left(\begin{array}{ccc}
a_2\epsilon&0&1\\
(a_1+a_2)\epsilon&1&1
\end{array}\right).
\end{align}
\end{ex}

\begin{ex}\label{ex2}
This example is a more sophisticated variant of Ex.\ \ref{ex1}. The limits $a_3\to0$ are singular in the facet method for this and the next example; see
main text after Ex.\ \ref{exsfa}. The result is in \eqref{eqex2fares}.
\begin{align}\label{eqex2}
\omega_2=&\;\frac{x_1^{-1+a_1\epsilon}x_2^{-1+a_2\epsilon}(x_1+t_1x_2)^{a_3\epsilon}}{(x_1+1)(x_2+1)}\mathrm{d}x_1\wedge\mathrm{d}x_2,\nonumber\\
\text{facets:}&\left(\begin{array}{ccc}
a_1\epsilon&1&0\\
a_2\epsilon&0&1\\
(a_1+a_2+a_3)\epsilon&1&1
\end{array}\right).
\end{align}
\end{ex}

\begin{ex}\label{ex3}
This is the previous example with a linear divergence. The result is in \eqref{eqex3fib1}.
\begin{align}\label{eqex3}
\omega_3=&\;\frac{x_1^{-1+a_1\epsilon}x_2^{-1+a_2\epsilon}(x_1+t_3x_2)^{-1+a_3\epsilon}}{(t_1x_1+1)(t_2x_2+1)}\mathrm{d}x_1\wedge\mathrm{d}x_2,\nonumber\\
\text{facets:}&\left(\begin{array}{ccc}
a_1\epsilon&1&0\\
a_2\epsilon&0&1\\
-1+(a_1+a_2+a_3)\epsilon&1&1
\end{array}\right).
\end{align}
\end{ex}

\begin{ex}\label{ex4}
A three dimensional version of Ex.\ \ref{ex1}. This example shows the need for deformation regularization in the facet method (see Ex.\ \ref{ex4fa}).
The result is in \eqref{ex4fibeq5}.
\begin{align}\label{eqex4}
\omega_4=&\;\frac{x_3^{-1+a_3\epsilon}(x_1+t_1x_3)^{-1+a_1\epsilon}(x_2+t_2x_3)^{-1+a_2\epsilon}}{(x_1+1)(x_2+1)(x_3+1)}\mathrm{d}x_1\wedge\mathrm{d}x_2\wedge\mathrm{d}x_3,\nonumber\\
\text{facets:}&\left(\begin{array}{cccc}
a_3\epsilon&0&0&1\\
(a_2+a_3)\epsilon&0&1&1\\
(a_1+a_3)\epsilon&1&0&1\\
(a_1+a_2+a_3)\epsilon&1&1&1
\end{array}\right).
\end{align}
\end{ex}

\begin{ex}\label{ex5}
This example has a more complex Newton polytope. Scaling vectors have entries in $\{0,1,2\}$. It also has a quadratic divergence.
The result is in \eqref{eqex5fares}.
\begin{align}\label{eqex5}
\omega_5=&\;\frac{x_1^{-1+a_1\epsilon}x_2^{-1+a_2\epsilon}(x_1+t_3x_2)^{a_3\epsilon}}{(x_1+t_1x_2^2)(t_2x_2+1)}\mathrm{d}x_1\wedge\mathrm{d}x_2,\nonumber\\
\text{facets:}&\left(\begin{array}{ccc}
a_1\epsilon&1&0\\
-1+(a_1+a_2+a_3)\epsilon&1&1\\
-2+(2a_1+a_2+a_3)\epsilon&2&1
\end{array}\right).
\end{align}
\end{ex}

\begin{ex}\label{extrop}
This example is taken from SubTropica \cite{subtrop} (Sect.\ 3.2.3.\ with coefficients $a_1=a_2=1$, $a_3=-3$).
It features singularities at 0 and $\infty$. We include this example to help making a comparison between our method and tropical subtraction in \cite{subtrop}.
The result is in \eqref{eqextropfares}.
\begin{align}\label{eqextrop}
\omega_6=&\;x_1^{-1+a_1\epsilon}x_2^{-1+a_2\epsilon}(x_1+x_2+1)^{a_3\epsilon}\mathrm{d}x_1\wedge\mathrm{d}x_2,\nonumber\\
\text{facets:}&\left(\begin{array}{ccc}
a_1\epsilon&1&0\\
a_2\epsilon&0&1\\
-(a_1+a_2+a_3)\epsilon&-1&-1
\end{array}\right).
\end{align}
\end{ex}

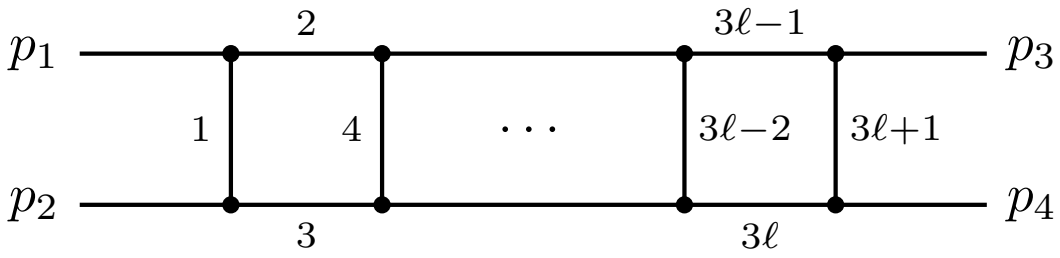
\begin{figure}
\begin{tikzpicture}
    \draw[thick] (0,0) -- (6,0);
    \draw[thick] (0,1) -- (6,1);
    \draw[thick] (1,0) -- (1,1);
    \draw[thick] (2,0) -- (2,1);
    \draw[thick] (4,0) -- (4,1);
    \draw[thick] (5,0) -- (5,1);
    \filldraw (1,0) circle (0.05);
    \filldraw (1,1) circle (0.05);
    \filldraw (2,0) circle (0.05);
    \filldraw (2,1) circle (0.05);
    \filldraw (4,0) circle (0.05);
    \filldraw (4,1) circle (0.05);
    \filldraw (5,0) circle (0.05);
    \filldraw (5,1) circle (0.05);
    \node at (0.8,0.5) {$\scriptstyle 1$};
    \node at (1.8,0.5) {$\scriptstyle 4$};
    \node at (4.4,0.5) {$\scriptstyle 3\ell-2$};
    \node at (5.4,0.5) {$\scriptstyle 3\ell+1$};
    \node at (3,0.5) {\dots};
    \node at (1.5,1.2) {$\scriptstyle 2$};
    \node at (4.5,1.2) {$\scriptstyle 3\ell-1$};
    \node at (1.5,-0.2) {$\scriptstyle 3$};
    \node at (4.5,-0.2) {$\scriptstyle 3\ell$};
    \node at (-0.3,1) {$p_1$};
    \node at (-0.3,0) {$p_2$};
    \node at (6.3,1) {$p_3$};
    \node at (6.3,0) {$p_4$};
\end{tikzpicture}
\caption{The $\ell$ loop planar box ladder.}\label{figbox}
\end{figure}

\begin{ex}\label{exbox}
The planar massless onshell box ladders are a prototype calculation in perturbative QFT. The one loop calculation is simple enough to be handled with
the classical IBP method and {\tt\upshape HyperInt}. The two loop result was obtained by V. Smirnov in 1999 using Mellin-Barnes
techniques \cite{Smir99}. Later, V. Smirnov extended the result to three loops \cite{Smir03}.

The graph of the planar box ladder is depicted in Fig.\ \ref{figbox}. With the indicated labelling of the edges, the Feynman integral can be expressed in terms of the $\mathcal U$ and $\mathcal F$ polynomials (the first and the second Symanzik polynomials; see \cite{IZ}),
\begin{equation}\label{Psi}
{\mathcal{U}}_{\mathcal{B}^{(\ell)}}(x)=\Psi(x)=\sum_{\mathrm{span}\,T}\prod_{e\notin T}x_e,\quad
{\mathcal{F}}_{\mathcal{B}^{(\ell)}}(x,s,t)=\sum_{\mathrm{span}\,T_1\cup T_2}p(T_1)^2\prod_{e\notin T_1\cup T_2}x_e,
\end{equation}
where the sums are over spanning trees and two-forests in the Feynman graph and $p(T_1)$ is the sum of ingoing momenta in $T_1$. By momentum conservation, $p(T_1)=-p(T_2)$.

In the massless onshell case, the only invariants are
\begin{equation}
s=(p_1+p_2)^2,\quad t=(p_1+p_3)^2.
\end{equation}
By overall scale invariance, it suffices to evaluate the integral for $s=1$. This leads to the parametric integration form
\begin{align}\label{eqbox}
\omega_{\mathcal{B}^{(\ell)}}=&\;\frac{{\mathcal{U}}_{\mathcal{B}^{(\ell)}}(x)^{\ell-1+(\ell+1)\epsilon}}{{\mathcal{F}}_{\mathcal{B}^{(\ell)}}(x,1,t)^{\ell+1+\ell\epsilon}}\Bigg|_{x_{3\ell+1}=1}\mathrm{d}^{3\ell}x,\nonumber\\
\text{facets:}&\left(\begin{array}{ccccccccccccc}
-k\epsilon&1&\ldots&1&1&0&0&\ldots&1&0&0&1&0\\
-k\epsilon&1&\ldots&1&0&1&0&\ldots&0&1&0&0&1\\
-k\epsilon&-1&-1&0&-1&-1&0&\ldots&-1&-1&0&0\ldots&0\\
-k\epsilon&-1&0&-1&-1&0&-1&\ldots&-1&0&-1&0\ldots&0
\end{array}\right),
\end{align}
where $k$ runs from $1$ to $\ell$. In total, the box ladder has $4\ell$ singular facets, $2\ell$ with singularities at $0$ and $2\ell$ with singularities at $\infty$.
The $2\ell$ rows that are singular at $0$ have $k$ blocks $100$ or $010$ padded with a list of $1$s from the left. The last entry is deleted because it belongs to $x_{3\ell+1}=1$.
The $2\ell$ rows that are singular at $\infty$ have $k$ blocks $-\!1\!-\!10$ or $-\!10\!-\!1$ padded with a list of $0$s from the right.

The full Feynman integral for the ladder box has the normalization prefactor \eqref{cBl}; see \cite{Smir99,Smir03}.
The results by Smirnov were confirmed and the leading two pole orders could be conjectured to all loop orders in \eqref{Ball}.

With the \texttt{\upshape HyperInt} port used in \cite{QFTints}, the five loop ladder box could be calculated to order $\epsilon^0$.
\end{ex}

\begin{ex}\label{exHepp}
This example was suggested by E. Panzer. It is the most extreme case considered in this article. It features a complicated singularity structure that cannot be
resolved with the version of the facet method presented in Sect.\ \ref{sectfacet}.
It is possible to handle this example with the facet method using a suitably deformed integrand (see Ex.\ \ref{ex4fa}). This approach is not worked out in this article.

We fix a primitive graph $G$ (a graph without subdivergences; see e.g.\ \cite{Census}) with $\ell$ loops and $n+1=2\ell$ edges and consider its first Symanzik polynomial
$\mathcal{U}_G$.
Moreover, we choose a value $s=k+\epsilon$ where smaller values of $k$ lead to higher singularities (we consider $k=0$ and $k=-1$).
For $k\leq0$, the integral $I=\int_{\RR_+^n}\omega_G^s$ has a pole in $\epsilon$ of order $n$.
In the case $k=1$, the expansion in the integrand is convergent and regularization is trivial. 
\begin{align}\label{eqHepp}
\omega_G^s=&\;\frac{\prod_{i=1}^nx_i^{-1+s}}{{\mathcal{U}_G(x)}^{2s}}\Bigg|_{x_{n+1}=1}\mathrm{d}^nx,\nonumber\\
\text{facets ($W\!S_3$):}&\left(\begin{array}{cccccc}
\epsilon&\ldots&0&1&0&\ldots\\
\epsilon&0&1&1&1&0\\
\epsilon&1&1&0&0&1\\
\epsilon&1&1&1&1&1\\
\epsilon&\ldots&0&-1&0&\ldots\\
\epsilon&0&-1&0&-1&-1\\
\epsilon&-1&-1&-1&0&0\\
\epsilon&-1&-1&-1&-1&-1
\end{array}\right),
\end{align}
where we only give the facets in the simplest nontrivial case: $s=\epsilon$ and $G=W\!S_3$, the wheel with three spokes.
Rows 1 and 5 stand for $\pm1$ times the unit vectors in the five integration variables.
In total we have 16 singular facets, eight each with singularities at $0$ and $\infty$. The wheel with four spokes $W\!S_4$ has 25 singular facets.

For all graphs $G$, the case $s=\epsilon$ only has logarithmic singularities, while the case $s=-1+\epsilon$ only has linear singularities.
The benefit of considering this integral is that the coefficients of the leading pole terms are known \cite{HeppInt}. They are related to combinatorial invariants of the graph,
most notably the Hepp and the Martin invariants \cite{EPHepp,PYMartin}. This provides a test of the fibration method in a rather extreme case
(in particular for $s=-1+\epsilon$).

We find by experiment that for the wheel graphs at $s=\epsilon$ the coefficient of $\epsilon^k$ is a multiple zeta value of homogeneous weight $n+k$.
For $s=-1+\epsilon$, the coefficients mix weights. The results for $W\!S_3$ at $s=\epsilon$ and $s=-1+\epsilon$ are in \eqref{exHeppres}.
\end{ex}

%%%%%%%%%%%%%%%%%%%%%%%%%%%%%%%%%%%%%%%%%%%%%%%%%%%%%%%%%%%%%%%%%%%%%%%%%%%%%%%%%%%%%%%%%%%%%%%%%%%%%%%%%%
\section{The Newton polytope}\label{sectNewt}
\subsection{Scalings}
We consider the $n$ dimensional Euler integral
\begin{equation}\label{Euler}
I=\int_{\RR_+^n}\omega(x,\epsilon)=\int_{\RR_+^n}F(x,\epsilon)\mathrm{d}^nx=\int_{\RR_+^n}\prod_{i=1}^NP_i(x)^{n_i+a_i\epsilon}\mathrm{d}^nx,
\end{equation}
where $n_i\in\ZZ$, $a_i\in\RR$. The $P_i\in\RR[x]$ are polynomials in the variables $x_1,\ldots,x_n$.
The polynomials $P_i$ may also depend on parameters $t_1,t_2,\ldots$. These parameters are insignificant for the discussion in this section;
we may fix them to certain values in $\RR$. We also assume that each polynomial $P_i$ assumes positive values on $\RR_+^n$, so that singularities in an expansion
in $\epsilon$ can only arise at the boundary of $\RR_+^n$. A numerator polynomial ($n_i>0$, $a_i=0$) may have alternating signs and may depend on $\epsilon$.
In Euclidean QFT this setup is guaranteed by the fact that all polynomials have nonnegative coefficients, $P_i\in\RR_{\geq0}[x]$.

The expansion of the integral $I$ at $\epsilon=0$ provides a Laurent series $I=\sum_i c_i\epsilon^i$ that may have nontrivial pole terms of finite order.
The integrand is a holomorphic function in $\epsilon$. In the presence of pole terms in $I$, a naive expansion of the integrand must lead to integrals that are
singular at the boundary of the integration domain.

To determine the singular behavior of the expansion, we consider scalings of the integration variables
\begin{equation}
x_i\mapsto\lambda^{\rho_i}x_i,\quad\lambda>0,\;\rho_i\in\RR
\end{equation}
and study the scaling of the form $\omega(\lambda^\rho x,\epsilon)=\omega(\lambda^{\rho_1}x_1,\ldots,\lambda^{\rho_n}x_n,\epsilon)$ in the limit $\lambda\to0^+$.
We assume $\rho\neq0$ and obtain
\begin{equation}\label{sigmadef}
\omega(\lambda^\rho x,\epsilon)=\lambda^{\sigma(\rho,\epsilon)}f(x,\epsilon,\lambda)\mathrm{d}^nx,
\end{equation}
where the function $f$ is holomorphic in $\lambda$ at $\lambda=0$ with nonvanishing constant term, $f(x,\epsilon,0)\neq0$.

By \eqref{Euler}, the scaling weight $\sigma(\rho,\epsilon)$ has the form
\begin{equation}
\sigma(\rho,\epsilon)=\sigma(\rho,0)+\rho_0(\rho)\epsilon.
\end{equation}
If $\sigma(\rho,0)>0$ for all $\rho\neq0$, then the integral $I$ is regular in the sense that the expansion at $\epsilon=0$ can be done in the integrand
(the expansion commutes with integration).
Hence, we are interested in vectors $\rho$ with $\sigma(\rho,0)\leq0$.

\begin{ex}\label{ex21}
In Ex.\ \ref{ex2} we have
\begin{equation}
F(x,\epsilon)=\frac{x_1^{-1+a_1\epsilon}x_2^{-1+a_2\epsilon}(x_1+t_1x_2)^{a_3\epsilon}}{(x_1+1)(x_2+1)}.
\end{equation}
Testing all vectors $\rho=(\rho_1,\rho_2)\in\{-1,0,1\}^2$, we obtain the singular scalings $(\sigma(\rho,\epsilon),\rho)$ given in \eqref{eqex2}.
\end{ex}

\begin{ex}\label{ex51}
In Ex.\ \ref{ex5} we have
\begin{equation}
F(x,\epsilon)=\frac{x_1^{-1+a_1\epsilon}x_2^{-1+a_2\epsilon}(x_1+t_3x_2)^{a_3\epsilon}}{(x_1+t_1x_2^2)(t_2x_2+1)}.
\end{equation}
Testing all vectors $\rho=(\rho_1,\rho_2)\in\{-2,-1,0,1,2\}^2$, we obtain the singular scalings
\begin{equation}\label{ex5rho}
\left(\begin{array}{ccc}
a_1\epsilon&1&0\\
2a_1\epsilon&2&0\\
a_2\epsilon&0&1\\
2a_2\epsilon&0&2\\
-1+(a_1+a_2+a_3)\epsilon&1&1\\
-2+2(a_1+a_2+a_3)\epsilon&2&2\\
-2+(2a_1+a_2+a_3)\epsilon&2&1\\
-1+(a_1+2a_2+a_3)\epsilon&1&2
\end{array}\right).
\end{equation}
The list has redundant multiples; if $\rho$ has a scaling $\sigma(\rho,\epsilon)$ then $\alpha\rho$ has a scaling $\alpha\sigma(\rho,\epsilon)$.
The second, fourth and sixth entries in the list contain no new information.
Entries three and eight are redundant in the sense that IBPs with respect to the first entry, the fifth entry twice (linear divergence)
and the seventh entry three times (quadratic divergence) regularize the integrand, so that an expansion at $\epsilon=0$ becomes possible (see \eqref{eqex5}).
\end{ex}

\begin{ex}\label{extrop1}
In Ex.\ \ref{extrop} (from SubTropica \cite{subtrop}) we have
\begin{equation}
F(x,\epsilon)=x_1^{-1+a_1\epsilon}x_2^{-1+a_2\epsilon}(x_1+x_2+1)^{a_3\epsilon}.
\end{equation}
All nonzero vectors in the set $\rho=(\rho_1,\rho_2)\in\{-1,0,1\}^2$ are singular,
\begin{equation}\label{extroprho}
\left(\begin{array}{ccc}
a_1\epsilon&1&0\\
a_2\epsilon&0&1\\
(a_1+a_2)\epsilon&1&1\\
-(a_1+a_3)\epsilon&-1&0\\
-(a_2+a_3)\epsilon&0&-1\\
-(a_1+a_2+a_3)\epsilon&-1&-1\\
(-a_1+a_2-a_3)\epsilon&-1&1\\
(a_1-a_2-a_3)\epsilon&1&-1
\end{array}\right).
\end{equation}
Vectors $\rho$ with nonnegative entries correspond to singularities at $0$ while nonpositive $\rho$ indicate singularities at $\infty$.
Vectors with mixed entries may correspond to singularities at $0$ or at $\infty$, depending on the integration order.
If the integration order is such that the last nonzero entry is positive, the integral has a singularity at $0$ after an expansion at $\epsilon=0$.
Otherwise the singularity is at $\infty$. Only three vectors $\rho$ are essential for regularization (see \eqref{eqextrop}).
\end{ex}

From the above examples, we see that the list of singular vectors $\rho$ is redundant. Even without counting multiples, the list becomes infinite in
all of our examples when the entries of $\rho$ are not limited to finite subsets of $\ZZ$. In the following subsections,
we develop a tool that allows us to project onto essential singular vectors.

\subsection{Tropical geometry}
Tropical geometry was used very successfully for approximations and numerical evaluation of Feynman integrals \cite{MBtropical,EPHepp}.
Here, we use tropical geometry to understand singular scalings.

The min tropical map ${\mathrm{Trop}}$ is defined on polynomials in $\RR[x]=\RR[x_1,\ldots,x_n]$ by the properties (in \cite{subtrop} the max tropical map is used)
\begin{align}\label{trop}
{\mathrm{Trop}}(c)&=0,\quad c\in\RR\backslash\{0\},\quad{\mathrm{Trop}}(0)=\infty,\nonumber\\
{\mathrm{Trop}}(x_i)&=x_i,\quad i\in\{1,\ldots,n\},\nonumber\\
{\mathrm{Trop}}(P+Q)&=\min\{{\mathrm{Trop}}(P),{\mathrm{Trop}}(Q)\},\quad P,Q\in\RR[x]\text{ with no common monomials},\nonumber\\
{\mathrm{Trop}}(PQ)&={\mathrm{Trop}}(P)+{\mathrm{Trop}}(Q),\quad P,Q\in\RR[x].
\end{align}
The first and last identities in \eqref{trop} imply ${\mathrm{Trop}}(P^n)=n{\mathrm{Trop}}(P)$ for $n=0,1,2,\ldots$
which we extend to all $n\in\RR$. This allows us to define the tropicalization of rational functions or Euler integrands with noninteger exponents.
In the tropical setup we treat differential forms $\dd x_i$ as variables $x_i$ and obtain from \eqref{Euler},
\begin{equation}
{\mathrm{Trop}}(\omega(x,\epsilon))=\sum_{i=1}^nx_i+{\mathrm{Trop}}(F(x,\epsilon))=\sum_{i=1}^nx_i+\sum_{i=1}^N(n_i+a_i\epsilon){\mathrm{Trop}}(P_i(x)).
\end{equation}

\begin{ex}
In $\omega_5$ and $\omega_6$ from Exs.\ \ref{ex5} and \ref{extrop} (respectively) we have
\begin{align}
{\mathrm{Trop}}(\omega_5(x,\epsilon))&=a_1\epsilon x_1+a_2\epsilon x_2+a_3\epsilon\min\{x_1,x_2\}-\min\{x_1,2x_2\}-\min\{x_2,0\},\nonumber\\
{\mathrm{Trop}}(\omega_6(x,\epsilon))&=a_1\epsilon x_1+a_2\epsilon x_2+a_3\epsilon\min\{x_1,x_2,0\}.
\end{align}
\end{ex}

The scaling $x_i\mapsto\lambda^{\rho_i}x_i$ multiplies a monomial $x^m$ by $\lambda^{m\cdot\rho}$, where $m\cdot\rho=\sum_{i=1}^nm_i\rho_i$ is the scalar
product of the multi-exponent $m$ with $\rho$. On the other hand, the monomial $x^m$ in a polynomial $P$ contributes by $m\cdot x$ to the minimum in
${\mathrm{Trop}}(P)(x)$. Hence, the leading exponent in the limit $\lambda\to0^+$ of $P(\lambda^\rho x)$ equals ${\mathrm{Trop}}(P)(\rho)$.
By linearity, we obtain
\begin{equation}\label{Ntrop}
\sigma(\rho,\epsilon)={\mathrm{Trop}}(\omega)(\rho,\epsilon).
\end{equation}

\subsection{Newton polytope}
For every polynomial
\begin{equation}
P(x)=\sum_{m\in\supp(P)}c_mx^m,\quad c_m\neq0,
\end{equation}
where the sum is over all multi-exponents of $P$, we define
\begin{equation}
{\mathrm{Newt}}(P)={\mathrm{Conv}}(\supp(P))={\mathrm{Conv}}(\{m,x^m\text{ monomial in }P\})
\end{equation}
as the convex hull of the monomial exponents of $P$.

It follows that
\begin{align}\label{Newt}
{\mathrm{Newt}}(PQ)&={\mathrm{Newt}}(P)+{\mathrm{Newt}}(Q),\quad P,Q\in\RR[x],\nonumber\\
{\mathrm{Newt}}(P^n)&=n{\mathrm{Newt}}(P),\quad P\in\RR[x],\;n\in\{0,1,2,\ldots\}.
\end{align}
In the first identity, we used the Minkowski sum,
\begin{equation}
X+Y={\mathrm{Conv}}(\{x_i+y_j,i\in I,j\in J\})\quad\text{if}\quad X={\mathrm{Conv}}(\{x_i,i\in I\}),\;Y={\mathrm{Conv}}(\{y_j,j\in J\}).
\end{equation}
Because the Minkowski sum has no inverse, we can only extend the second identity in \eqref{Newt} to all $n\in\RR_+$.
We collect all factors in $\omega$ with positive exponents to $\num(\omega)$ where we include the differential form $\dd^nx$ as $\prod_ix_i$.
This allows us to define the numerator Newton polytope of $\omega$
\begin{equation}\label{Newtnum}
{\mathrm{Newt}}(\num(\omega))=\left(\begin{array}{c}1\\
\vdots\\1\end{array}\right)+\sum_{i,n_i+a_i\epsilon>0}(n_i+a_i\epsilon){\mathrm{Newt}}(P_i)
\end{equation}
and likewise the denominator Newton polytope ${\mathrm{Newt}}(\denom(\omega))$ for all factors of $\omega$ with negative exponents.

In this article, we are interested in vectors that are normal to the facets of the Newton polytope.
From \eqref{Newt}, it follows that positive exponents do not affect the set of facet normals.
Moreover, it suffices to consider polynomial factors that are not monomials (monomial factors only shift the position of a Newton polytope).
Accordingly, it is useful to define the Newton polytope of the Euler integration form $\omega$ as
\begin{equation}\label{Newtomega}
{\mathrm{Newt}}(\omega)={\mathrm{Newt}}\Big(\prod_iP_i\Big)=\sum_i{\mathrm{Newt}}(P_i),
\end{equation}
where the product and the sum are over all $i$, such that the polynomial $P_i$ is not a monomial. Note that in ${\mathrm{Newt}}(\omega)$, we do not
distinguish between numerators and denominators.

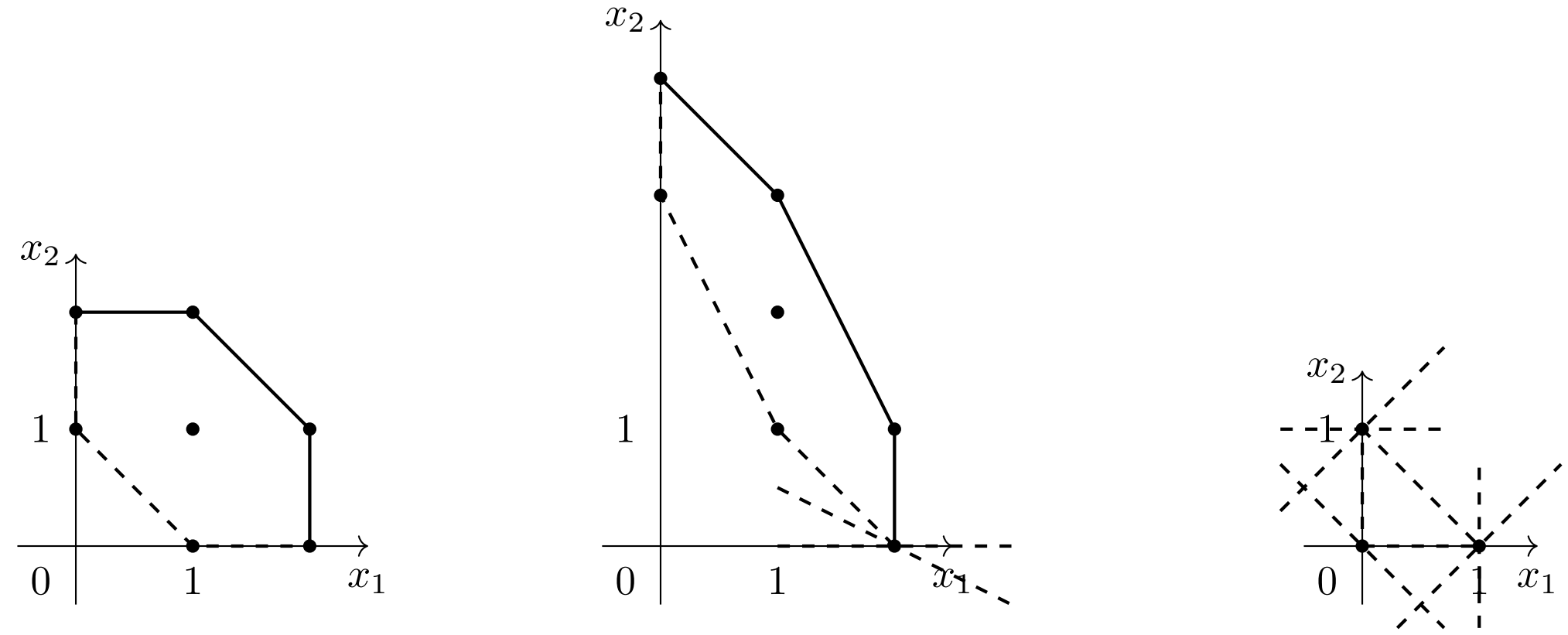
\begin{figure}
\begin{tikzpicture}
    \draw[thick] (-3,0) -- (-3,1) -- (-4,2) -- (-5,2);
    \draw[thick,dashed] (-5,2) -- (-5,1) -- (-4,0) -- (-3,0);
    \draw[thick] (0,4) -- (1,3) -- (2,1) -- (2,0);
    \draw[thick,dashed] (2,0) -- (1,1) -- (0,3) -- (0,4);
    \draw[thick,dashed] (1,0) -- (3,0);
    \draw[thick,dashed] (1,0.5) -- (3,-0.5);
    \draw[thick,dashed] (6,0) -- (7,0) -- (6,1) -- (6,0);
    \draw[thick,dashed] (7,-0.7) -- (7,0.7);
    \draw[thick,dashed] (5.3,1) -- (6.7,1);
    \draw[thick,dashed] (5.3,0.7) -- (6.7,-0.7);
    \draw[thick,dashed] (6.3,-0.7) -- (7.7,0.7);
    \draw[thick,dashed] (5.3,0.3) -- (6.7,1.7);
    \draw[->] (-5.5,0) -- (-2.5,0);
    \draw[->] (-5,-0.5) -- (-5,2.5);
    \draw[->] (-0.5,0) -- (2.5,0);
    \draw[->] (0,-0.5) -- (0,4.5);
    \draw[->] (5.5,0) -- (7.5,0);
    \draw[->] (6,-0.5) -- (6,1.5);
    \filldraw (-4,0) circle (0.05);
    \filldraw (-3,0) circle (0.05);
    \filldraw (-5,1) circle (0.05);
    \filldraw (-4,1) circle (0.05);
    \filldraw (-3,1) circle (0.05);
    \filldraw (-5,2) circle (0.05);
    \filldraw (-4,2) circle (0.05);
    \filldraw (0,3) circle (0.05);
    \filldraw (0,4) circle (0.05);
    \filldraw (1,2) circle (0.05);
    \filldraw (1,1) circle (0.05);
    \filldraw (1,3) circle (0.05);
    \filldraw (2,0) circle (0.05);
    \filldraw (2,1) circle (0.05);
    \filldraw (6,0) circle (0.05);
    \filldraw (7,0) circle (0.05);
    \filldraw (6,1) circle (0.05);
    \node at (-5.3,-0.3) {$0$};
    \node at (-4,-0.3) {$1$};
    \node at (-5.3,1) {$1$};
    \node at (-0.3,-0.3) {$0$};
    \node at (1,-0.3) {$1$};
    \node at (-0.3,1) {$1$};
    \node at (5.7,-0.3) {$0$};
    \node at (7,-0.3) {$1$};
    \node at (5.7,1) {$1$};
    \node at (-2.5,-0.3) {$x_1$};
    \node at (-5.3,2.5) {$x_2$};
    \node at (2.5,-0.3) {$x_1$};
    \node at (-0.3,4.5) {$x_2$};
    \node at (7.5,-0.3) {$x_1$};
    \node at (5.7,1.5) {$x_2$};
\end{tikzpicture}
\caption{The Newton polytopes of Exs.\ \ref{ex1}, \ref{ex2}, \ref{ex3} (left), \ref{ex5} (middle) and \ref{extrop} (right).
The dots are the multi-exponents, the dashed lines are singular hyperplanes whose inner normals are in Eqs.\ \eqref{eqex2}, \eqref{ex5rho} and \eqref{extroprho}.
Only the hyperplanes that are also facets of the Newton polytope are relevant for regularization; see Eqs.\ \eqref{eqex5} and \eqref{eqextrop}.}\label{figNewt}
\end{figure}

Note that the normals of singular facets always point inwards in ${\mathrm{Newt}}(\omega)$. It is easy to check if a given facet of ${\mathrm{Newt}}(\omega)$ is singular.
In general, however, it is a nontrivial task to find all facets of a Newton polytope.

\begin{ex}
In the setup of Exs.\ \ref{ex1}, \ref{ex5} and \ref{extrop} we have (see Figure \ref{figNewt})
\begin{align}
{\mathrm{Newt}}(\omega_1)&={\mathrm{Newt}}((x_1+t_1x_2)(x_1+1)(x_2+1))={\mathrm{Newt}}(x_1^2x_2+x_1^2+x_1x_2+x_1+x_1x_2^2+x_2^2+x_2)\nonumber\\
&={\mathrm{Conv}}\left(\genfrac(){0pt}{}{2}{1},\genfrac(){0pt}{}{2}{0},\genfrac(){0pt}{}{1}{1},\genfrac(){0pt}{}{1}{0},\genfrac(){0pt}{}{1}{2},
\genfrac(){0pt}{}{0}{2},\genfrac(){0pt}{}{0}{1}\right),\nonumber\\
{\mathrm{Newt}}(\omega_5)&={\mathrm{Newt}}((x_1+t_3x_2)(x_1+t_1x_2^2)(t_2x_2+1))={\mathrm{Newt}}(x_1^2x_2+x_1^2+x_1x_2^3+x_1x_2^2+x_1x_2+x_2^4+x_2^3)\nonumber\\
&={\mathrm{Conv}}\left(\genfrac(){0pt}{}{2}{1},\genfrac(){0pt}{}{2}{0},\genfrac(){0pt}{}{1}{3},\genfrac(){0pt}{}{1}{2},\genfrac(){0pt}{}{1}{1},\genfrac(){0pt}{}{0}{4},
\genfrac(){0pt}{}{0}{3}\right),\\
{\mathrm{Newt}}(\omega_6)&={\mathrm{Newt}}(x_1+x_2+1)={\mathrm{Conv}}\left(
\genfrac(){0pt}{}{1}{0},\genfrac(){0pt}{}{0}{1},\genfrac(){0pt}{}{0}{0}\right).\nonumber
\end{align}
In \eqref{ex5rho}, the rows with $\rho=(0,1)$ and $\rho=(1,2)$ do not correspond to inner facet normals of the Newton polytope.
They can be dropped together with the scaling duplicates (rows 2,4,6).
In \eqref{extroprho}, only the rows with $\rho=(1,0),(0,1),(-1,-1)$ are inner facet normals of the Newton polytope. All other rows can be dropped.
\end{ex}

We see in Ex.\ \ref{extrop} that we cannot set $\epsilon=0$ before calculating the Newton polytope: the polytope of $\omega(x,0)$ collapses to a point.
In many examples (like in the box ladders, Ex.\ \ref{exbox}), one can drop contributions from numerators to the Newton polytope.
In general, this is not possible. In the case $s=-1+\epsilon$ of Ex.\ \ref{exHepp}, the Newton polytope is only supported by the numerator.

\subsection{A simple algorithm}
Finding the facets of a polytope is a classic problem in mathematics. An implementation that is often used as standard tool is {\tt polymake} \cite{polymake2,polymake1}.
A mathematically precise regularization should first determine the facets of the Newton polytope of the integration form
and then check if their normal vectors correspond to singular scalings.
At high loop orders in QFT, the polynomials $P_i$ become so large that finding the facets of the Newton polytope can be challenging.

In this article, the determination of singular facets is only a side problem. The main result is how to expand the integral in the regulator $\epsilon$ if the singular
facets are known. To obtain self-contained algorithms without programming effort, we chose a simplistic approach that utilizes the fact that in QFT normal vectors
typically only have entries in $\{-1,0,1\}$. In many cases (like the box ladders) 1s and $-1$s do not mix in normal vectors (see \eqref{eqbox}) which further simplifies
the search for normal vectors. We proceed as follows (see Appendix).

We choose integer components for $\rho$ and fix a maximum $k$ for their absolute values. In Exs.\ \ref{ex21}, \ref{ex51} and \ref{extrop1} we had $k=1,2,1$, respectively.
In the Appendix, we use $k=1/2$ for the case that normal vectors have entries in $\{0,1\}$ or $\{0,-1\}$ only (entries $\{0,-1\}$ are related to entries
$\{0,1\}$ with $\rho_{n+1}=1$ in a projective setup where $x_{n+1}=1$ is the projective coordinate).
Then, we determine all singular $\rho$ by calculating $\sigma(\rho,\epsilon)$ and checking if $\sigma(\rho,0)\leq0$.
We collect the points of the Newton polytope on the singular boundary hyperplane orthogonal to $\rho$ and drop $\rho$ if its points are contained
in another singular boundary hyperplane (using a poset structure). The surviving $\rho$ are the singular facets for a fixed value of $k$.
In Fig.\ \ref{figNewt} we see that only a single point of the Newton polytope lies on irrelevant singular hyperplanes. This point always lies on a singular facet
with two points of the Newton polytope.

When we increase $k$, the number of singular facets stabilizes at the correct result.
Although in practice $k=1/2$ or $k=1$ often suffices, we have no general a priori information on the minimal value of $k$ that provides the full set of singular facets. 
Hence, it is preferable to first determine the facets of the Newton polytope in a mathematically precise way, and then check for singularities.

\subsection{The geometry of singular facets}
An Euler integral \eqref{Euler} is convergent for fixed $\epsilon\in\RR$ if and only if for all vectors $\rho\in\RR^n\backslash\{0\}$
the integration form $\omega$ has the positive scaling $\sigma(\rho,\epsilon)>0$.
We use the tropical description of $\sigma(\rho,\epsilon)$ in \eqref{Ntrop} and
split ${\mathrm{Trop}}(\omega)(\rho,\epsilon)$ into a numerator part with positive exponents (including $\dd^nx$) and a denominator part,
\begin{equation}\label{Reps1}
\sigma(\rho,\epsilon)>0\Leftrightarrow{\mathrm{Trop}}(\num(\omega)(\rho,\epsilon))>{\mathrm{Trop}}(\denom(\omega)(\rho,\epsilon)).
\end{equation}
By definition of the min tropical map \eqref{trop} and the Newton polytope, it follows that for every multi-exponent $p$ in ${\mathrm{Newt}}(\num(\omega))$
there exists a multi-exponent $q$ in ${\mathrm{Newt}}(\denom(\omega))$ such that $p\cdot\rho>q\cdot\rho$.
If we interpret $\pm\rho$ as the two normals of the hyperplane $h=\{x\cdot\rho=0\}$, we see that $p$ must sit inside the two hyperplanes parallel to $h$
that bound ${\mathrm{Newt}}(\denom(\omega))$. Because this holds for every hyperplane, the numerator Newton polytope must lie in the interior of the denominator
Newton polytope,

\begin{equation}\label{Ifinite}
I=\int\omega\text{ exists}\Leftrightarrow{\mathrm{Newt}}(\num(\omega))\subset{\mathrm{Int}}{\mathrm{Newt}}(\denom(\omega)).
\end{equation}

If \eqref{Ifinite} holds in a neighborhood of $\epsilon=0$, the expansion at $\epsilon=0$ in the integrand is regular.
\begin{ex}
We assume $a_1,a_2,-a_3>0$ in Ex.\ \ref{extrop}. The numerator Newton polytope is the point $(a_1\epsilon,a_2\epsilon)$ while the denominator polytope is
the simplex bounded by $(0,0),(-a_3\epsilon,0),(0,-a_3\epsilon)$ with facet $x_1+x_2=-a_3\epsilon$. The integral $I_6$ is convergent if $a_1+a_2<-a_3$.
\end{ex}
If the expansion at $\epsilon=0$ in the integrand is divergent, then the denominator Newton polytope has a facet such that not all points of the numerator Newton polytope
lie inside of the denominator polytope.

In fact, it is not sufficient to only consider facets of the denominator Newton polytope. For $s=-1+\epsilon$ in Ex.\ \ref{exHepp} the denominator Newton polytope
is a point and the facets of the numerator Newton polytope become important. Likewise, it is not possible to set $\epsilon=0$ before calculating the Newton polytopes.
In this limit, facets may get lost. The importance of the terms with exponents $\epsilon$ is evident in the expansion in $\epsilon$ where such factors generate logarithms.
More generally, the IBP regularization reduces exponents, so that numerators and $\epsilon$ exponents become denominators.

The mathematical theory of regularization of Euler integrals by IBPs is in \cite{NP}.
Note that, although we do not use IBP for regularization, we still use the results in this theory to restrict the set of singular scalings to a finite minimal set.

\begin{ex}
Ex.\ \ref{ex2} has three singular facets with normal vectors $(1,0)$, $(0,1)$ and $(1,1)$. In the limit $\epsilon=0$ the Newton polytope
shrinks to a unit square with singular facets $(1,0)$ and $(0,1)$. Regularization with IBP along $(1,0)$ (say) generates a term
$$
\partial_{x_1}(x_1+t_1x_2)^{a_3\epsilon}=a_3\epsilon(x_1+t_1x_2)^{-1+a_3\epsilon}.
$$
At order $\epsilon^1$, it introduces the denominator $x_1+t_1x_2$ that is absent for $\epsilon=0$.
This denominator changes the Newton polytope at $\epsilon=0$ to the left graph in Fig.\ \ref{figNewt}.
The integral $I_2=\int\omega_2$ demands regularization along the facet orthogonal to $(1,1)$ before expansion at $\epsilon=0$, see \eqref{eqex2fares}.
\end{ex}

The length scales in the numerator and denominator Newton polytopes of $\omega$ are related to the values of the exponents $n_i+a_i\epsilon$ while the angles are independent.
For its normal vectors, we can ignore these exponents. Also monomials are insignificant. Hence, it suffices to analyze the facets of ${\mathrm{Newt}}(\omega)=
{\mathrm{Newt}}(\prod_i P_i)$ defined in \eqref{Newtomega} and depicted in Fig.\ \ref{figNewt}.
A singular scaling $\rho$ always corresponds to an inner normal vector of ${\mathrm{Newt}}(\omega)$.
For the calculation of $\sigma(\rho,\epsilon)$ we use the full $\omega$ including its exponents, monomials and the differential form $\dd^nx$.

It is a classical result that regularization can always be achieved by a finite number of IBPs with respect to singular facets in the following way \cite{NP,HyperInt}.

Let $\rho$ be an inner facet normal of ${\mathrm{Newt}}(\omega)$. We assume that the Euler integral $I$ converges in some range of $\epsilon$ while
the expansion at $\epsilon=0$ may be singular. A scaling of all variables by $x_i\mapsto\lambda^{\rho_i}x_i$ does not change $I$. Hence (see \eqref{sigmadef}),
\begin{equation}\label{dlambda}
0=\frac{\mathrm{d}}{\mathrm{d}\lambda}\Big|_1I=
\frac{\mathrm{d}}{\mathrm{d}\lambda}\Big|_1\int_{\RR_+^n}\!F(\lambda^\rho x,\epsilon)\dd^n\lambda^\rho x=
\frac{\mathrm{d}}{\mathrm{d}\lambda}\Big|_1\int_{\RR_+^n}\!\lambda^{\sigma(\rho,\epsilon)}f(x,\epsilon,\lambda)\dd^nx
=\sigma(\rho,\epsilon)I+\int_{\RR_+^n}\frac{\mathrm{d}}{\mathrm{d}\lambda}\Big|_1f(x,\epsilon,\lambda)\dd^nx.
\end{equation}
We obtain
\begin{equation}\label{Iibp}
I=-\frac1{\sigma(\rho,\epsilon)}\int_{\RR_+^n}\frac{\mathrm{d}}{\mathrm{d}\lambda}\Big|_1f(x,\epsilon,\lambda)\dd^nx
\end{equation}
which is the higher-dimensional analog of the IBPs used in Sects.\ \ref{sectintro} and \ref{sect1dim}. Equation \eqref{Iibp} is equivalent to
\begin{equation}\label{Iibp2}
I=-\frac1{\sigma(\rho,\epsilon)}\int_{\RR_+^n}\Big(\sum_{i=1}^n\rho_i-\sigma(\rho,\epsilon)+\sum_i\rho_ix_i\partial_{x_i}\Big)F(x)\dd^nx
\end{equation}
which follows from the first two identities in \eqref{dlambda}. However, in \eqref{Iibp} we see that the constant term $f(x,\epsilon,0)$
is killed by differentiation. This term is responsible for the leading singularity at $\epsilon=0$. So, IBP improves the behavior of the integrand
with respect to expansion at $\epsilon=0$.
If $\rho$ is a facet normal of ${\mathrm{Newt}}(\denom(\omega))$, then this facet moves outward; if it is a facet normal of ${\mathrm{Newt}}(\num(\omega))$,
then this facet moves inwards or becomes a denominator. After a finite number of these IBP regularizations, Equation \eqref{Ifinite} will be satisfied.

\subsection{Face forms}
An inner facet normal $\rho$ of the Newton polytope ${\mathrm{Newt}}(\omega)$ is combined with the $\epsilon$ coefficient $\rho_0$ of $\sigma(\rho,\epsilon)$
to a vector $(\rho_0,\rho)$ (see Sects.\ \ref{sect1dim} and \ref{sectex}). We arbitrarily order the set of these augmented facet normals to a rectangular matrix $P$;
see \eqref{Sigma}. We use the notation $\rho_{ij}$ for the entries of $P$, so that in the following
$\rho_i=(\rho_{i0},\ldots,\rho_{in})\in\RR^{n+1}\backslash\{0\}/\RR_+$ is the augmented facet normal in row $i$ of $P=(\rho_{ij})$.
The rows of $P$ are defined up to multiplication with a positive scalar, $\rho_i\sim\alpha\rho_i$ for $\alpha>0$.

We fix an integration order $x_1,x_2,\ldots,x_n$ and a row index $i$ in $P$. Let $k$ be such that $\rho_{ik}\neq0$ is the last nonzero
entry in $\rho_i$ (i.e.\ $\rho_i=(\rho_{i0},\ldots,\rho_{ik},0,\ldots,0))$.
The facet $(n-1)$ form $\omega^i(x,\epsilon)$ is defined as the $\lambda^{\rho_{i0}\epsilon}\dd x_k$ coefficient of $\omega(\lambda^{\rho_i}x,\epsilon)$
evaluated at $x_k=1$ and $\lambda=0$ using the regularization \eqref{reg} (where $\lambda^{\rho_i}x=(\lambda^{\rho_{ij}}x_j)_{j=1,\ldots,n}$), see \eqref{F_s},
\begin{equation}\label{omega_s}
\omega^i(x,\epsilon)=[\lambda^{\rho_{i0}\epsilon}\mathrm{d}x_k]\omega(\lambda^{\rho_i}x,\epsilon)|_{x_k=1,\lambda=0,{\mathrm{reg}}}.
\end{equation}
Note that the right hand side has a pole of order $-\sigma(\rho_i,0)$ in $\lambda$ so that in the case of nonlogarithmic singularities we need to take
the regularized limit $\lambda=0$.
We take the limit after projecting onto the scaling $\lambda^{\rho_{i0}\epsilon}$.
Terms with different scaling $\lambda^{a\epsilon}$, $a\neq\rho_{i0}$ do not contribute to $\omega^i(x,\epsilon)$. First taking the regularized limit $\lambda=0$
would give unwanted terms due to $\lambda^{a\epsilon-\rho_{i0}\epsilon}|_{\lambda=0,{\mathrm{reg}}}=1$.

\begin{ex}\label{ex32}
We consider Ex.\ \ref{ex3} with integration order $x_1,x_2$. From \eqref{eqex3} we read off
\begin{equation}
\omega_3=\frac{x_1^{-1+a_1\epsilon}x_2^{-1+a_2\epsilon}(x_1+t_3x_2)^{-1+a_3\epsilon}}{(t_1x_1+1)(t_2x_2+1)}\mathrm{d}x_1\wedge\mathrm{d}x_2,\quad
P_3=\left(\begin{array}{ccc}
a_1&1&0\\
a_2&0&1\\
a_1+a_2+a_3&1&1
\end{array}\right).
\end{equation}

We obtain
\begin{equation}\label{eqex32}
\omega_3^1=\frac{x_2^{-1+a_2\epsilon}(t_3x_2)^{-1+a_3\epsilon}}{t_2x_2+1}\mathrm{d}x_2,\quad
\omega_3^2=\frac{x_1^{-1+a_1\epsilon}x_1^{-1+a_3\epsilon}}{t_1x_1+1}\mathrm{d}x_1.
\end{equation}
The calculation of $\omega_3^3$ requires taking a regularized limit. We have
\begin{equation}\label{s3}
\omega_3^3=\frac{x_1^{-1+a_1\epsilon}x_2^{-1+a_2\epsilon}(x_1+t_3x_2)^{-1+a_3\epsilon}}{\lambda(t_1\lambda x_1+1)(t_2\lambda x_2+1)}\mathrm{d}x_1\Big|_{x_2=1,\lambda=0,{\mathrm{reg}}}=-x_1^{-1+a_1\epsilon}(x_1+t_3)^{-1+a_3\epsilon}(t_1x_1+t_2)\mathrm{d}x_1.
\end{equation}
Note that any positive multiple $\alpha\rho_3$ of $\rho_3$ gives $\lambda\mapsto\lambda^\alpha$ with the same result.
\end{ex}

To investigate the scaling behavior of the facet form $\omega^1$ (say), we consider two scalings $x\mapsto\lambda_1^{\rho_1}\lambda_2^{\rho_2}x$ where we first take the limit
$\lambda_1\to0^+$ to obtain $\omega^1$ and then take $\lambda_2\to0^+$ to study the scaling of $\omega^1$. In this situation, Equation \eqref{sigmadef} becomes
\begin{equation}\label{sigmadef2}
\omega(\lambda_1^{\rho_1}\lambda_2^{\rho_2}x,\epsilon)=\lambda_1^{\sigma(\rho_1,\epsilon)}\lambda_2^{\sigma(\rho_2,\epsilon)}f(x,\epsilon,\lambda_1,\lambda_2)\mathrm{d}^nx,
\end{equation}
with $f(x,\epsilon,\lambda_1,0)\neq0\neq f(x,\epsilon,0,\lambda_2)$. As above, let $k$ be the label of the last nonzero entry in $\rho_1$. We have
\begin{equation}
\lambda_1^{\rho_1}\lambda_2^{\rho_2}x=\lambda_1^{\rho_1}\lambda_2^{\frac{\rho_{2k}}{\rho_{1k}}\rho_1}\lambda_2^{\rho_2-\frac{\rho_{2k}}{\rho_{1k}}\rho_1}x
=\tilde\lambda_1^{\rho_1}\lambda_2^{\tilde\rho_2}x,
\end{equation}
where $\tilde\lambda_1=\lambda_1\lambda_2^{\rho_{2k}/\rho_{1k}}$ and $\tilde\rho_2=\rho_2-\frac{\rho_{2k}}{\rho_{1k}}\rho_1$.
We (equivalently) calculate $\omega^1$ by taking the limit $\tilde\lambda_1\to0^+$. The benefit of this transformation is that $\tilde\rho_2$ has zero $k$th component,
$\tilde\rho_{2k}=0$, so that the scaling with $\tilde\rho_2$ is not affected by setting $x_k=1$ in the calculation of $\omega^1$. Because in \eqref{sigmadef2}
\begin{equation}
\lambda_1^{\sigma(\rho_1,\epsilon)}\lambda_2^{\sigma(\rho_2,\epsilon)}=
\tilde\lambda_1^{\sigma(\rho_1,\epsilon)}\lambda_2^{\sigma(\rho_2,\epsilon)-\frac{\rho_{2k}}{\rho_{1k}}\sigma(\rho_1,\epsilon)},
\end{equation}
we expect $\omega^1$ to have the scaling $\sigma(\omega^1)(\tilde\rho_2,\epsilon)=\sigma(\rho_2,\epsilon)-\frac{\rho_{2k}}{\rho_{1k}}\sigma(\rho_1,\epsilon)$
leading to $\tilde\rho_{20}=\rho_{20}-\frac{\rho_{2k}}{\rho_{1k}}\rho_{10}$.
The scaling matrix $P(\omega^1)$ is expected to have a row
\begin{equation}\label{eqrho1}
\rho_2-\frac{\rho_{2k}}{\rho_{1k}}\rho_1
\end{equation}
with deleted zero entry at label $k$.

If $k_i$ is the label of the last nonzero entry in row $i$ of $P$, we define the reduced scaling matrix
\begin{equation}
P^i=\Big(P-\frac1{\rho_{ik_i}}(Pe_{k_i})(e_i^TP)\Big)^{i,k_i},
\end{equation}
where the $e_\bullet$ are unit vectors.
The superscripts $i,k_i$ refer to the deletion of the $i$th row and $k_i$th column in the matrix product.

If $f(x,\epsilon,0,0)=0$ in \eqref{sigmadef2}, the scaling of $\omega^1$ can change. Thus, it is possible that rows in
$P^i$ are spurious as they do not correspond to any singular scalings in $\omega^i$. Every singular scaling in $\omega^i$, however, is seen in some row of $P^i$, so that
$P(\omega^i)$ is a submatrix of $P^i$.

\begin{ex}\label{ex32a}
In Ex.\ \ref{ex3}, we obtain the reduced scaling matrices (see Ex.\ \ref{ex32})
\begin{equation}\label{P3}
P_3^1=\left(\begin{array}{cc}
a_2&1\\
a_2+a_3&1
\end{array}\right),\quad
P_3^2=\left(\begin{array}{cc}
a_1&1\\
a_1+a_3&1
\end{array}\right),\quad
P_3^3=\left(\begin{array}{cc}
a_1&1\\
-a_1-a_3&-1
\end{array}\right).
\end{equation}
From \eqref{eqex32}, we see that $\omega_3^1$ is singular at $x_2=0$ with scaling coefficient $a_2+a_3$. Likewise, $\omega_3^2$ is singular at $x_1=0$
with scaling coefficient $a_1+a_3$. The first rows in the reduced matrices $P_3^1$ and $P_3^2$ are spurious.
\end{ex}

In the case of higher order singularities, it may happen that a facet form becomes fully regular although its reduced scaling matrix is nontrivial.

\begin{ex}
Performing classical IBP regularization of Ex.\ \ref{ex3} with respect to $x_1$, we obtain $I_3=\frac1{a_1\epsilon}\int\omega_{3'}$ with
\begin{align}\label{eqex3ibp}
\omega_{3'}=&\;\frac{x_1^{a_1\epsilon}x_2^{-1+a_2\epsilon}(x_1+t_3x_2)^{-2+a_3\epsilon}((2-a_3\epsilon)x_1t_1+t_1t_3x_2+(1-a_3\epsilon))}{(t_1x_1+1)^2(t_2x_2+1)}
\mathrm{d}x_1\wedge\mathrm{d}x_2,\nonumber\\
P_{3'}=&\left(\begin{array}{ccc}
a_2&0&1\\
a_1+a_2+a_3&1&1
\end{array}\right).
\end{align}
The facet normal $(1,0)$ has been regularized and hence drops from the facets in \eqref{eqex3}. The other facets are unchanged.
The facet form with respect to the second row is
\begin{align}
\omega_{3'}^2=&\;\frac{x_1^{a_1\epsilon}(x_1+t_3)^{-2+a_3\epsilon}((2-a_3\epsilon)x_1\lambda t_1+t_1t_3\lambda+(1-a_3\epsilon))}{\lambda(t_1x_1\lambda+1)^2(t_2\lambda+1)}
\mathrm{d}x_1\Big|_{\lambda=0,{\mathrm{reg}}}\nonumber\\
=&\;x_1^{a_1\epsilon}(x_1+t_3)^{-2+a_3\epsilon}(a_3\epsilon x_1t_1+t_1t_3-(1-a_3\epsilon)t_2)\mathrm{d}x_1.
\end{align}
The reduced matrix $P_{3'}^2=(-a_1-a_3,-1)$ reproduces the singular scaling of $\omega_{3'}^2$ at $x_1=\infty$.
For $a_3=0$, however, the form $\omega_{3'}^2$ is regular and the facet normal $(-a_1,-1)$ is spurious.
\end{ex}
The facet form $\omega^i$ has a Newton polytope ${\mathrm{Newt}}(\omega^i)$ of dimension $n-1$. It can happen that the reduced scaling matrix $P^i$
has a row that corresponds to a singularity of $\omega^i$ but not to a facet normal of ${\mathrm{Newt}}(\omega^i)$.
In this case, the singularity can be dropped as it is not necessary to regularize $\omega^i$; see Ex.\ \ref{ex4fib}.

The process of facet reduction iterates, leading to ($n-m$) face forms and reduced scaling matrices,
\begin{equation}
\omega^I(x,\epsilon)=\omega^{i_1,\ldots,i_m}(x,\epsilon)=(\omega^{i_1,\ldots,i_{m-1}})^{i_m}(x,\epsilon),\quad P^I=P^{i_1,\ldots,i_m}=(P^{i_1,\ldots,i_{m-1}})^{i_m},
\end{equation}
where the labels refer to the rows in $P$.
The face form $\omega^I$ is a differential form of degree $n-m$ in a certain subset of the integration variables.
We typically reduce backwards in the integration sequence, starting with the last integration variable $x_k$ that has a singular scaling $\rho_{ik}\neq0$;
see Appendix.

It can be useful to consider the reduced scaling matrix $P^I$ as submatrix of the row echelon matrix $P$ obtained by the reductions with respect to
rows $I$. For programming convenience, we used this approach in the Appendix, where we nullified the rows corresponding to facets that have been reduced.
This allows us to keep track of the labels $i_k$ in the reduced scaling matrices where otherwise, due to row eliminations, the labels shift.

\begin{ex}\label{ex33}
We continue Ex.\ \ref{ex3} (see Exs.\ \ref{ex32} and \ref{ex32a}). The 1 face forms $\omega_3^i$ and their matrices are in \eqref{eqex32}, \eqref{s3} and \eqref{P3}.
We obtain the following 0 forms,
\begin{align}\label{eqex33}
\omega_3^{1,2}=&\;0,&\omega_3^{1,3}&=\frac{x_2^{-2+(a_2+a_3)\epsilon}t_3^{-1+a_3\epsilon}}{\lambda(t_2\lambda x_2+1)}\Big|_{x_2=1,\lambda=0,{\mathrm{reg}}}
=-t_2t_3^{-1+a_3\epsilon},\nonumber\\
\omega_3^{2,1}=&\;0,&\omega_3^{2,3}&=\frac{x_1^{-2+(a_1+a_3)\epsilon}}{\lambda(t_1\lambda x_1+1)}\Big|_{x_1=1,\lambda=0,{\mathrm{reg}}}=-t_1,\nonumber\\
\omega_3^{3,1}=&\;-t_2t_3^{-1+a_3\epsilon},&\omega_3^{3,2}&=x_1^{-1+a_1\epsilon}(x_1+\lambda t_3)^{-1+a_3\epsilon}(-t_1x_1-\lambda t_2)\Big|_{x_1=1,\lambda=0}=-t_1.
\end{align}
\end{ex}

In the above example, different reduction orders lead to identical face forms. This is always true for the reduced scaling matrices $P^I$ but in case
of identical rows in the reduction of $P$, higher order singularities can lead to face forms that are sensitive to the reduction order.
Note that in a non-normal-crossing setup, (regularized) limits may fail to commute,
\begin{equation}
b=\lim_{\lambda_2=0}\lim_{\lambda_1=0}\frac{a\lambda_1+b\lambda_2}{\lambda_1+\lambda_2}\neq a=\lim_{\lambda_1=0}\lim_{\lambda_2=0}\frac{a\lambda_1+b\lambda_2}{\lambda_1+\lambda_2},
\quad\text{for }a\neq b, \end{equation}
where the three lines $\lambda_1=0$, $\lambda_2=0$ and $\lambda_1+\lambda_2=0$ intersect in the single point $\lambda_1=\lambda_2=0$.
Such a non-normal-crossing setup causes problems in the facet method where commuting limits are required, see Sect.\ \ref{sectfacet}.

\begin{ex}\label{ex3sing}
We set $a_3=0$ in Ex.\ \ref{ex3}. Equations \eqref{eqex32}, \eqref{s3} and \eqref{P3} reduce to
\begin{align}\label{eqex3sing}
\omega_{30}^1=&\;\frac{x_2^{-2+a_2\epsilon}}{t_3(t_2x_2+1)}\mathrm{d}x_2,\quad P_{30}^1=\left(\begin{array}{cc}a_2&1\\a_2&1\end{array}\right),\quad
\omega_{30}^2=\frac{x_1^{-2+a_1\epsilon}}{t_1x_1+1}\mathrm{d}x_1,\quad P_{30}^2=\left(\begin{array}{cc}a_1&1\\a_1&1\end{array}\right),\nonumber\\
\omega_{30}^3=&\;-\frac{(t_1x_1+t_2)x_1^{-1+a_1\epsilon}}{x_1+t_3}\mathrm{d}x_1,\quad P_{30}^3=\left(\begin{array}{cc}a_1&1\\-a_1&-1\end{array}\right).
\end{align}
In $P_{30}^1$ and $P_{30}^2$ we have duplicate rows. It becomes impossible to discriminate between the two choices of facets to construct the 0 forms. We obtain

\begin{equation}\label{o21}
\omega_{30}^{1,2}=\omega_{30}^{1,3}=\omega_{30}^{3,1}=-\frac{t_2}{t_3},\quad\omega_{30}^{2,1}=\omega_{30}^{2,3}=\omega_{30}^{3,2}=-t_1.
\end{equation}
Facet reductions $1,3$ and $2,3$ commute and reproduce the limit $a_3=0$ of the generic result \eqref{eqex33}.
The reductions $1$ and $2$ that led to duplicate rows in $P_{30}^1$ and $P_{30}^2$ neither commute nor do they vanish as in the generic case.
\end{ex}
In the above example, we specialized an exponent coefficient to zero leading to duplicate rows from the reduction of a matrix $P$ with nonzero cokernel.
In Ex.\ \ref{ex4} we have an analogous situation with fully general exponent coefficients. Although the limits for the 0 face forms commute in Ex.\ \ref{ex4}, the
situation leads to problems in the facet method; see Ex.\ \ref{ex4fa}.

%%%%%%%%%%%%%%%%%%%%%%%%%%%%%%%%%%%%%%%%%%%%%%%%%%%%%%%%%%%%%%%%%%%%%%%%%%%%%%%%%%%%%%%%%%%%%%%%%%%%%%%%%%

\section{The fibration method}\label{sectfib}
The fibration method iterates one-dimensional regularization as described in Sect.\ \ref{sect1dim}.
Equation \eqref{Ireg13} also holds for forms $\omega$ of higher degree, so that we can use it for the last integration in an $n$-dimensional integral
where the $\omega^i=\omega^i(x,\epsilon)$ are $(n-1)$ forms. The sum in \eqref{Ireg13} is over the labels $i$ with $\rho_{in}\neq0$.
The singularities of the $\omega^i$ are obtained by reducing the scaling matrix $P$ with respect to row $i$ (see Sect.\ \ref{sectNewt}).

We iterate the procedure of one-dimensional regularization for both terms on the right hand side of \eqref{Ireg13} backwards in the integration sequence
until we reach $x_1$. Note that we do not have to start from scratch when we calculate the singular facets of the face forms $\omega^I$, $I=(i_1,\ldots,i_m)$ because their
singular facets are rows in the reduced scaling matrices $P^I$.

\begin{ex}\label{ex1fib}
In Ex.\ \ref{ex1}, we have
\begin{align}
\omega_1&=\frac{(x_1+t_1x_2)^{-1+a_1\epsilon}x_2^{-1+a_2\epsilon}}{(x_1+1)(x_2+1)}\mathrm{d}x_1\wedge\mathrm{d}x_2,\quad
P_1=\left(\begin{array}{ccc}a_2&0&1\\a_1+a_2&1&1\end{array}\right),\nonumber\\
\omega_1^1&=\frac{x_1^{-1+a_1\epsilon}}{x_1+1}\mathrm{d} x_1,\quad
P_1^1=(a_1\; 1),\quad\omega_1^2=(x_1+t_1)^{-1+a_1\epsilon}\mathrm{d} x_1,\quad
P_1^2=(-a_1\; -1).
\end{align}
The prefactors of $\int\omega_1^1$ and $\int\omega_1^2$ are $1/a_2\epsilon$ and $1/(a_1+a_2)\epsilon$, respectively (see \eqref{Ireg13}).
The forms $\omega_1^1$ and $\omega_1^2$ have singularities at $x_1=0$ and $x_1=\infty$, respectively, with scaling weights $\pm a_1\epsilon$.
This is consistent with the reduced matrices $P_1^1$ and $P_1^2$. We obtain the 0 face forms $\omega_1^{1,2}=\omega_1^{2,1}=1$ with prefactors $1/(\pm a_1\epsilon)$
which multiply the prefactors of $\int\omega_1^1$ and $\int\omega_1^2$. Their sum simplifies to

\begin{equation}\label{ex1fib2}
\frac1{a_2\epsilon a_1\epsilon}+\frac1{(a_1+a_2)\epsilon(-a_1)\epsilon}=\frac1{(a_1+a_2)a_2\epsilon^2},
\end{equation}
which is the inverse of the product of the singular scalings of the facets along which we have reduced.
We will see in Sect.\ \ref{sectfacet} that this is a general feature of higher dimensional regularization of singular integrals.
Altogether, we obtain

\begin{equation}\label{ex1fib3}
I_1=I_{1,\mathrm{reg}}+\frac1{a_2\epsilon}\int_{0,{\mathrm{reg}}}^\infty\frac{x_1^{-1+a_1\epsilon}}{x_1+1}\mathrm{d} x_1+
\frac1{(a_1+a_2)\epsilon}\int_{0,{\mathrm{reg}}}^\infty(x_1+t_1)^{-1+a_1\epsilon}\mathrm{d} x_1+\frac1{(a_1+a_2)a_2\epsilon^2}.
\end{equation}
\end{ex}

The limit $a_1=0$ in \eqref{ex1fib3} is termwise regular. The derivation of the constant term, however, is singular in this limit (see \eqref{ex1fib2}).
Emergence of zero scalings during the iterated reduction along facets is a general obstacle of the fibration method.
The solution is simple: it suffices to deform the original form $\omega$
\begin{equation}\label{ex1fib4}
\omega\mapsto\prod_{i=1}^nx_i^{\delta_i\epsilon}\omega
\end{equation}
with a product of scaling factors $\delta_i$. We try to calculate the limits $\delta_i\to0$ in each correction term before integration.
If this is not possible for some $i$ because the prefactor is divergent, then we take the limit $\delta_i\to0$ in the sum of all terms after integration;
see Ex.\ \ref{exHeppfi}.

\begin{ex}\label{ex1fibreg}
We set $a_1=0$ in Ex.\ \ref{ex1} and deform $\omega_1$ according to \eqref{ex1fib4}, yielding
\begin{equation}
\omega_{10}=\frac{x_1^{\delta_1\epsilon}x_2^{-1+(\delta_2+a_2)\epsilon}}{(x_1+t_1x_2)(x_1+1)(x_2+1)}\mathrm{d}x_1\wedge\mathrm{d}x_2,\quad
P_{10}=\left(\begin{array}{ccc}\delta_2+a_2&0&1\\\delta_1+\delta_2+a_2&1&1\end{array}\right).
\end{equation}
The reduction of the form $\omega_{10}$ is analogous to Ex.\ \ref{ex1fib}, where \eqref{ex1fib2} becomes
\begin{equation}\label{ex1fib5}
\frac1{(\delta_2+a_2)\epsilon\delta_1\epsilon}+\frac1{(\delta_1+\delta_2+a_2)\epsilon(-\delta_1)\epsilon}=\frac1{(\delta_1+\delta_2+a_2)(\delta_2+a_2)\epsilon^2}
\stackrel{\delta_1=\delta_2=0}{\longrightarrow}\frac1{a_2^2\epsilon^2}.
\end{equation}
\end{ex}

Because every fibration variable $x_i$ is regularized with an independent parameter $\delta_i$, zero scaling exponents are excluded.

As explained in the previous section, it can happen that rows in the reduced scaling matrices $P^i$ drop out.

\begin{ex}\label{ex3fib}
The face forms of Ex.\ \ref{ex3} were calculated in Exs.\ \ref{ex32} and \ref{ex33}. The face forms $\omega_3^{1,2}$ and $\omega_3^{2,1}$ are zero.
As in \eqref{ex1fib2}, the prefactors for the reduction with respect to facets $2,3$ and $3,2$ add up to the inverse of the product of the facet scalings. We obtain
\begin{align}\label{eqex3fib1}
I_3=&\;I_{3,\mathrm{reg}}+\frac{t_3^{-1+a_3\epsilon}}{a_1\epsilon}\int_{0,{\mathrm{reg}}}^\infty\frac{x_2^{-2+(a_2+a_3)\epsilon}}{t_2x_2+1}\mathrm{d}x_2+
\frac1{a_2\epsilon}\int_{0,{\mathrm{reg}}}^\infty\frac{x_1^{-2+(a_1+a_3)\epsilon}}{t_1x_1+1}\mathrm{d}x_1\nonumber\\
&-\,\frac1{(a_1+a_2+a_3)\epsilon}\int_{0,{\mathrm{reg}}}^\infty x_1^{-1+a_1\epsilon}(x_1+t_3)^{-1+a_3\epsilon}(t_1x_1+t_2)\mathrm{d}x_1\nonumber\\
&-\,\frac{t_2t_3^{-1+a_3\epsilon}}{a_1(a_1+a_2+a_3)\epsilon^2}-\frac{t_1}{a_2(a_1+a_2+a_3)\epsilon^2}.
\end{align}
\end{ex}

In the singular setup of Ex.\ \ref{ex3sing} where $a_3=0$, only one of the duplicate rows from the reductions of facets $1$ or $2$ enters the result.

The following example shows that it can be useful to reduce the scaling matrix $P^i$ to facet normals of ${\mathrm{Newt}}(\omega^i)$.

\begin{ex}\label{ex4fib}
The three-dimensional integral in Ex.\ \ref{ex4} is more comprehensive. We have (see \eqref{eqex4})
\begin{equation}\label{eqex4fib}
\omega_4=\frac{x_3^{-1+a_3\epsilon}(x_1+t_1x_3)^{-1+a_1\epsilon}(x_2+t_2x_3)^{-1+a_2\epsilon}}{(x_1+1)(x_2+1)(x_3+1)}\mathrm{d}x_1\wedge\mathrm{d}x_2\wedge\mathrm{d}x_3,\quad
P_4=\left(\begin{array}{cccc}
a_3&0&0&1\\
a_2+a_3&0&1&1\\
a_1+a_3&1&0&1\\
a_1+a_2+a_3&1&1&1
\end{array}\right).
\end{equation}
All singularities are of logarithmic type at $x_3=0$. For the face forms and the reduced scaling matrices we obtain
\begin{align}\label{ex4fibeq1}
&\omega_4^1=\frac{x_1^{-1+a_1\epsilon}x_2^{-1+a_2\epsilon}}{(x_1+1)(x_2+1)}\mathrm{d}x_1\wedge\mathrm{d}x_2,
&P_4^1=&\left(\begin{array}{ccc}
a_2&0&1\\
a_1&1&0\\
a_1+a_2&1&1
\end{array}\right),
\nonumber\\
&\omega_4^2=\frac{x_1^{-1+a_1\epsilon}(x_2+t_2)^{-1+a_2\epsilon}}{x_1+1}\mathrm{d}x_1\wedge\mathrm{d}x_2,
&P_4^2=&\left(\begin{array}{ccc}
-a_2&0&-1\\
a_1-a_2&1&-1\\
a_1&1&0
\end{array}\right),
\nonumber\\
&\omega_4^3=\frac{(x_1+t_1)^{-1+a_1\epsilon}x_2^{-1+a_2\epsilon}}{x_2+1}\mathrm{d}x_1\wedge\mathrm{d}x_2,
&P_4^3=&\left(\begin{array}{ccc}
-a_1&-1&0\\
-a_1+a_2&-1&1\\
a_2&0&1
\end{array}\right),
\nonumber\\
&\omega_4^4=(x_1+t_1)^{-1+a_1\epsilon}(x_2+t_2)^{-1+a_2\epsilon}\mathrm{d}x_1\wedge\mathrm{d}x_2,
&P_4^4=&\left(\begin{array}{ccc}
-a_1-a_2&-1&-1\\
-a_1&-1&0\\
-a_2&0&-1
\end{array}\right).
\end{align}
The reduced Newton polytopes of all $\omega_4^i$ are unit squares. A scaling $\rho=(\pm1,\pm1)$ (for all four signs)
does not correspond to a facet of the unit square. These scalings correspond to the face forms
\begin{equation}\label{ex4fibeq2}
\omega_4^{1,4}=\omega_4^{4,1}=\omega_4^{2,3}=\omega_4^{3,2}=x_1^{-1+a_1\epsilon}\mathrm{d}x_1,\quad
P_4^{1,4}=P_4^{4,1}=P_4^{2,3}=P_4^{3,2}=\left(\begin{array}{cc}
-a_1&-1\\
a_1&1
\end{array}\right).
\end{equation}
The integral $\int_{0,{\mathrm{reg}}}^\infty x_1^{-1+a_1\epsilon}\mathrm{d}x_1=0$ to all orders in $\epsilon$ so that
these forms can be ignored.

All double reductions are independent of their reduction order. The remaining face forms are
\begin{align}\label{ex4fibeq3}
\omega_4^{1,2}=\omega_4^{2,1}=&\;\frac{x_1^{-1+a_1\epsilon}}{x_1+1}\mathrm{d}x_1,
&P_4^{1,2}=P_4^{2,1}=&\left(\begin{array}{cc}
a_1&1\\
a_1&1
\end{array}\right),\nonumber\\
\omega_4^{1,3}=\omega_4^{3,1}=&\;\frac{x_2^{-1+a_2\epsilon}}{x_2+1}\mathrm{d}x_2,
&P_4^{1,3}=P_4^{3,1}=&\left(\begin{array}{cc}
a_2&1\\
a_2&1
\end{array}\right),\nonumber\\
\omega_4^{2,4}=\omega_4^{4,2}=&\;(x_2+t_2)^{-1+a_2\epsilon}\mathrm{d}x_2,
&P_4^{2,4}=P_4^{4,2}=&\left(\begin{array}{cc}
-a_2&-1\\
-a_2&-1
\end{array}\right),\nonumber\\
\omega_4^{3,4}=\omega_4^{4,3}=&\;(x_1+t_1)^{-1+a_1\epsilon}\mathrm{d}x_1,
&P_4^{3,4}=P_4^{4,3}=&\left(\begin{array}{cc}
-a_1&-1\\
-a_1&-1
\end{array}\right).
\end{align}
Related to a nonzero cokernel in $P$, we encounter duplicate rows in all scaling matrices. We find for all 0 face forms, $\omega_4^{ijk}=1$.

The prefactors of the 1 face forms follow the same pattern as in previous examples; they are given by the inverse of the product of the facet scalings.
To calculate the coefficient of the 0 face form, we need to keep track of the integration sequence. The reduction follows the
inverse integration sequence, leading to the following facet contributions: $(1,2,\bullet)$, $(2,1,\bullet)$, $(3,4,\bullet)$, $(4,3,\bullet)$,
where $\bullet$ stands for one of the two identical third reductions.
Note that the sequences $(1,3,\bullet)$, $(3,1,\bullet)$, $(2,4,\bullet)$ and $(4,2,\bullet)$ do not contribute because they treat the $x_1$
integration before the $x_2$ integration.

From the scaling matrices in Eqs.\ \eqref{ex4fibeq1}, \eqref{ex4fibeq3}, we read off the four terms of the 0 form prefactor,
\begin{align}\label{ex4fibeq4}
&\frac1{a_3a_2a_1\epsilon^3}+\frac1{(a_2+a_3)(-a_2)a_1\epsilon^3}+\frac1{(a_1+a_3)a_2(-a_1)\epsilon^3}+\frac1{(a_1+a_2+a_3)(-a_2)(-a_1)\epsilon^3}\nonumber\\
&\quad=\frac{a_1+a_2+2a_3}{a_3(a_1+a_3)(a_2+a_3)(a_1+a_2+a_3)\epsilon^3}.
\end{align}
Altogether we obtain
\begin{align}\label{ex4fibeq5}
I_4=&\;I_{4,\mathrm{reg}}+
\frac1{a_3\epsilon}\int_{0,{\mathrm{reg}}}^\infty\int_{0,{\mathrm{reg}}}^\infty\omega_4^1+
\frac1{(a_2+a_3)\epsilon}\int_{0,{\mathrm{reg}}}^\infty\int_{0,{\mathrm{reg}}}^\infty\omega_4^2+
\frac1{(a_1+a_3)\epsilon}\int_{0,{\mathrm{reg}}}^\infty\int_{0,{\mathrm{reg}}}^\infty\omega_4^3\nonumber\\
&+\,\frac1{(a_1+a_2+a_3)\epsilon}\int_{0,{\mathrm{reg}}}^\infty\int_{0,{\mathrm{reg}}}^\infty\omega_4^4
+\frac1{(a_2+a_3)a_3\epsilon^2}\int_{0,{\mathrm{reg}}}^\infty\omega_4^{1,2}+
\frac1{(a_1+a_3)a_3\epsilon^2}\int_{0,{\mathrm{reg}}}^\infty\omega_4^{1,3}\nonumber\\
&+\,\frac1{(a_2+a_3)(a_1+a_2+a_3)\epsilon^2}\int_{0,{\mathrm{reg}}}^\infty\omega_4^{2,4}+
\frac1{(a_1+a_3)(a_1+a_2+a_3)\epsilon^2}\int_{0,{\mathrm{reg}}}^\infty\omega_4^{3,4}\nonumber\\
&+\,\frac{a_1+a_2+2a_3}{a_3(a_1+a_3)(a_2+a_3)(a_1+a_2+a_3)\epsilon^3},
\end{align}
where the face forms are defined in \eqref{ex4fibeq1} and \eqref{ex4fibeq3}.
\end{ex}
Note that the constant term in the previous example does not connect trivially to inverse products of facet scalings.
There are four ways to choose three facet scalings in $P$. The sum of the inverse of their products is
$$
\frac{a_3+(a_1+a_3)+(a_2+a_3)+(a_1+a_2+a_3)}{a_3(a_1+a_3)(a_2+a_3)(a_1+a_2+a_3)\epsilon^3}
$$
which is twice the prefactor \eqref{ex4fibeq4} of the 0 form. This is also a consequence of $P$ having a nonzero cokernel; see Ex.\ \ref{ex4fa}.

The last example in this section was provided by E. Panzer in \cite{HeppInt}. It has the most complicated singularity structure of all examples considered here.
At $\epsilon=0$, the graph polynomial enters the integrand in the numerator (or drops out); the divisors are coordinate hyperplanes $x_i=0$. This setup allows one
to calculate the leading pole orders independently via residue methods. The coefficients are given by known combinatorial invariants of the graph \cite{HeppInt}.
Both their intricate singularity structure and the known coefficients make these integrals ideal test cases for the fibration method.

\begin{ex}\label{exHeppfi}
We consider Ex.\ \ref{exHepp} for the wheel with three spokes ($W\!S_3$, the tetrahedron or the complete graph with four vertices) with $s=\epsilon$ and $s=-1+\epsilon$.
Collecting identical integrands, the fibration method produces lists with 53 and 246 different integrals, respectively.
After integration, the leading pole orders are as follows.
\begin{align}\label{exHeppres}
I_{W\!S_3}^{\epsilon}(\epsilon)=&\;\Big(768\zeta(3)^2 - \frac{246\zeta(2)^3}5\Big)\epsilon - 1080\zeta(2)\zeta(3) + 600\zeta(5) + \frac{198\zeta(2)^2}\epsilon
+ \frac{360\zeta(3)}{\epsilon^2} - \frac{252\zeta(2)}{\epsilon^3} + \frac{84}{\epsilon^5}\nonumber\\
&\quad +\, O(\epsilon^2),\nonumber\\
I_{W\!S_3}^{-1+\epsilon}(\epsilon)=&\;\frac{2376\zeta(2)^2 - 7560\zeta(2) - 15840\zeta(3)}{\epsilon} + 
\frac{4320\zeta(3) + 11088\zeta(2) + 2520}{\epsilon^2} +
\frac{-3024\zeta(2) + 2520}{\epsilon^3}\nonumber\\
&\quad -\, \frac{3696}{\epsilon^4} + \frac{1008}{\epsilon^5}+O(\epsilon^0).
\end{align}
We also calculated the wheels with four and five spokes, $W\!S_4$ and $W\!S_5$. All results are consistent with the combinatorial data in \cite{HeppInt}.

Empirically, for $s=\epsilon$ the coefficient of $\epsilon^k$ has uniform weight $k+2\ell-1$ for $W\!S_\ell$.
The first multiple zeta value that is not a sum of products of single zetas in $I_{W\!S_3}^\epsilon$ has weight 11 (order $\epsilon^6$). To obtain this result,
we used the parametric integration tool in \cite{QFTints}.
\end{ex}

Example \ref{exHepp} is the only case in our list of examples where taking the limit $\delta_i=0$ of some regulators is not possible on the integrand level.
Only after integration, all poles in the $\delta_i$ cancel.
The singularity structure of this example is too complicated to use the facet method in the version presented in Sect.\ \ref{sectfacet}.

%%%%%%%%%%%%%%%%%%%%%%%%%%%%%%%%%%%%%%%%%%%%%%%%%%%%%%%%%%%%%%%%%%%%%%%%%%%%%%%%%%%%%%%%%%%%%%%%%%%%%%%%%%

\section{The facet method}\label{sectfacet}
We saw in the previous section (see Exs.\ \ref{ex3fib} and \ref{ex4fib}) that different reduction orders often give the same face form.
The sum of the prefactors simplifies to the reciprocal of the product of the facet scaling coefficients.

This is a pattern that can be used in some cases to obtain the correction term prefactors directly.
As will be explained below, the pattern only works in certain normal setups. For any $I\subseteq\{1,\ldots,|P|\}$, the general structure of the prefactor of $\omega^I$ is
\begin{equation}\label{cI}
c_I=\frac{|\det(P_{I,J})|}{(\prod_{i\in I}\rho_{i0})\epsilon^{|I|}},
\end{equation}
where $P_{I,J}$ is the $|I|\times|I|$ submatrix of the scaling matrix $P$ consisting of the rows in $I$ and the columns $J=\{k_i,i\in I\}$ of last nonzero
entries in the successive reductions.

Under certain conditions, we prove the formula for the prefactor in \eqref{cI} by induction over the dimension $n$ of the integral.
To do this, we choose a set of facets $I$ and assume that all reduction orders in $I$ lead to the same face form $\omega^I$.
We formally perform the last integration over $x_n$. If $\rho_{in}=0$ for all $i\in I$, then the integration over $x_n$ does not affect the
structure of $c_I$ and the result follows immediately by induction.
Otherwise, at least one $i\in I$ has $\rho_{in}\neq0$. If there is no duplicate row in $P$ with at least one index $i\in I$ such that $\rho_{in}\neq0$,
then we obtain from \eqref{Ireg13} and \eqref{cI},
\begin{equation}\label{cIderiv}
c_I=\sum_{\genfrac{}{}{0pt}{}{i\in I}{\rho_{in}\neq0}}\frac{|\rho_{in}|}{\rho_{i0}}\frac{|\det(P^i_{I\backslash i,J\backslash n})|}
{(\prod_{j\in I\backslash i}\rho^i_{j0})\epsilon^{|I|}}.
\end{equation}
We have (see \eqref{eqrho1})
\begin{equation}\label{sij}
\rho^i_{j0}=\rho_{j0}-\frac{\rho_{jn}}{\rho_{in}}\rho_{i0}.
\end{equation}
We use row transformations to get zero entries in the last column for all rows $\neq i$ in $P_{I,J}$. This gives
\begin{equation}
\det(P_{I,J})=\pm \rho_{in}\det(P^i_{I\backslash i,J\backslash n}).
\end{equation}
So, the numerators in \eqref{cIderiv} are all equal to the numerator in \eqref{cI}.

We fix an $i\in I$ with $\rho_{in}\neq0$ and study $c_I/|\det(P_{I,J})|$, i.e.\ the right hand side of \eqref{cIderiv} with unit numerator.
The denominator of \eqref{cIderiv} is simplified by calculating the partial fraction decomposition with respect to the variable $\rho_{i0}$.
The residue at $\rho_{i0}=0$ in \eqref{cIderiv} is obtained by multiplication with $\rho_{i0}$ followed by the evaluation at $\rho_{i0}=0$.
Only the term $i$ contributes and with \eqref{sij} the residue has the value $1/\prod_{j\in I\backslash i}\rho_{j0}\epsilon^{|I|}$.
In a similar way, we obtain the residue at
$$
\rho_{i0}=\frac{\rho_{in}}{\rho_{jn}}\rho_{j0}.
$$
The terms $i,j$ have denominators $\rho^i_{j0},\rho^j_{i0}$ which both contribute to the residue.
A quick calculation shows that the contributions sum up to zero. No other term has a factor that depends on $\rho_{i0}$.
Moreover, the limit of $\rho_{i0}\to\infty$ of the right hand side of \eqref{cIderiv} stripped of its numerator is zero
because each denominator has degree $\geq1$ in $\rho_{i0}$. So, there is no polynomial part in the partial fraction decomposition
which establishes the result if the induction hypothesis is justified.

The induction hypothesis is that no reduced scaling matrix $P^K$, $K\subseteq I$ has duplicate rows modulo multiplication with
positive scalars. This is true for all $I$ if (but not only if because we discriminate rows that differ by a sign) $P$ has trivial cokernel.

We will see in subsequent examples that it is sometimes possible to use the facet formula \eqref{cI} even if $P$ has nontrivial cokernel.
A general facet method demands selection rules that determine which row in a set of duplicate rows should be used in \eqref{cI}.
In Ex.\ \ref{ex4fa} such a selection rule is obtained from a deformation of the integration form. This deformation amounts to
choosing a `simplicial refinement' of the cone spanned by the scaling vectors $\rho_i$, $i\in I$ without their zero components \cite{Salv}.
The unconditional facet method is implemented in the program of the appendix; a proof is in \cite{Claude}.

\begin{ex}\label{exsfa}
We recover the result for Ex.\ \ref{ex1} in \eqref{ex1fib3}.

In Ex.\ \ref{ex2} we have
\begin{align}\label{eqex2fa}
\omega_2^1=&\;\frac{t_1^{a_3\epsilon}x_2^{-1+(a_2+a_3)\epsilon}}{x_2+1}\mathrm{d}x_2,&P_2^1&=
\left(\begin{array}{cc}
a_2&1\\
a_2+a_3&1
\end{array}\right),\nonumber\\
\omega_2^2=&\;\frac{x_1^{-1+(a_1+a_3)\epsilon}}{x_1+1}\mathrm{d}x_1,&P_2^2&=
\left(\begin{array}{cc}
a_1&1\\
a_1+a_3&1
\end{array}\right),\nonumber\\
\omega_2^3=&\;x_1^{-1+a_1\epsilon}(x_1+t_1)^{a_3\epsilon}\mathrm{d}x_1,&P_2^3&=
\left(\begin{array}{cc}
a_1&1\\
-a_1-a_3&-1
\end{array}\right).
\end{align}
As in Ex.\ \ref{ex32a}, the facet form $\omega_2^1$ has scaling coefficient $a_2+a_3$ that is not compatible with the first row of its scaling matrix $P_2^1$.
Likewise, the scaling of $\omega_2^2$ is not seen in the first row of $P_2^2$.
This eliminates the contribution of the facets $\{1,2\}$. For the other 0 forms we have $\omega_2^{1,3}=\omega_2^{3,1}=t_1^{a_3\epsilon}$
and $\omega_2^{2,3}=\omega_2^{3,2}=1$ leading to
\begin{align}\label{eqex2fares}
I_2=&\;I_{2,\mathrm{reg}}+\frac{t_1^{a_3\epsilon}}{a_1\epsilon}\int_{0,{\mathrm{reg}}}^\infty\frac{x_2^{-1+(a_2+a_3)\epsilon}}{x_2+1}\mathrm{d}x_2+
\frac1{a_2\epsilon}\int_{0,{\mathrm{reg}}}^\infty\frac{x_1^{-1+(a_1+a_3)\epsilon}}{x_1+1}\mathrm{d}x_1\nonumber\\
&+\,\frac1{(a_1+a_2+a_3)\epsilon}\int_{0,{\mathrm{reg}}}^\infty x_1^{-1+a_1\epsilon}(x_1+t_1)^{a_3\epsilon}\mathrm{d}x_1
+\frac{a_1+t_1^{a_3\epsilon}a_2}{a_1a_2(a_1+a_2+a_3)\epsilon^2}.
\end{align}

A similar calculation gives the result \eqref{eqex3fib1} for Ex.\ \ref{ex3}.

In Ex.\ \ref{extrop} we have
\begin{align}\label{eqextropfa}
\omega_6^1=&\;x_2^{-1+a_2\epsilon}(x_2+1)^{a_3\epsilon}\mathrm{d}x_2,&P_6^1=&
\left(\begin{array}{cc}
a_2&1\\
-a_2-a_3&-1
\end{array}\right),\nonumber\\
\omega_6^2=&\;x_1^{-1+a_1\epsilon}(x_1+1)^{a_3\epsilon}\mathrm{d}x_1,&P_6^2=&
\left(\begin{array}{cc}
a_1&1\\
-a_1-a_3&-1
\end{array}\right),\nonumber\\
\omega_6^3=&\;x_1^{-1+a_1\epsilon}(x_1+1)^{a_3\epsilon}\mathrm{d}x_1,&P_6^3=&
\left(\begin{array}{cc}
a_1&1\\
-a_1-a_3&-1
\end{array}\right).
\end{align}
The scalings of the facet forms match the entries of their scaling matrices. The 0 face forms are $1$.
Collecting equal integrands, we obtain
\begin{align}\label{eqextropfares}
I_6=&\;I_{6,\mathrm{reg}}+\frac1{a_1\epsilon}\int_{0,{\mathrm{reg}}}^\infty x_2^{-1+a_2\epsilon}(x_2+1)^{a_3\epsilon}\mathrm{d}x_2+
\frac{a_1+a_3}{a_2(a_1+a_2+a_3)\epsilon}\int_{0,{\mathrm{reg}}}^\infty x_1^{-1+a_1\epsilon}(x_1+1)^{a_3\epsilon}\mathrm{d}x_1\nonumber\\
&+\,\frac{a_3}{a_1a_2(a_1+a_2+a_3)\epsilon^2}.
\end{align}
\end{ex}

A nonzero cokernel in the scaling matrix $P$ can give rise to a nonnormal setup in the reduction.
We saw in Ex.\ \ref{ex3sing} that setting $a_3=0$ in Ex.\ \ref{ex3} leads to noncommuting limits and double rows in reduced scaling matrices;
see \eqref{eqex3sing}.

From the generic case $a_3\neq0$, we know that we need to keep the reduction along the facets $\{1,3\}$ and $\{2,3\}$ and drop the reduction along the facets $\{1,2\}$.
So, the forms $\omega_{30}^{1,2}=-t_2/t_3\neq\omega_{30}^{2,1}=-t_1$ in \eqref{o21} with prefactor $1/a_1a_2\epsilon^2$ should not enter the result.
It is a general feature of the facet method that dropouts may happen that cannot easily be identified by the scaling.

There are two methods to handle this nonnormal situation related to a nonzero cokernel in $P$.
One option is to use generic exponent coefficients that resolve the cokernel and provide the selection rule. This happens when we reinstall the
$a_3$ dependence in Ex.\ \ref{ex3}. Note that extra parameters for general exponents do not lead to an increase of computational complexity
because in the facet method the exponents are not involved in a calculation, see Ex.\ \ref{ex5fa}.

When generic coefficients fail to resolve the cokernel, one can deform the integrand so that the cokernel is resolved; see Ex.\ \ref{ex4fa}.
Deformation factors $x_i^{\delta_i\epsilon}$ were used in the fibration method (Sect.\ \ref{sectfib}), but monomial deformations do not work
for the facet method. Nonmonomial deformations change the shape of the Newton polytope ${\mathrm{Newt}}(\omega)$ by adding new facets.
These facets should have nonsingular scaling normals, because otherwise the scaling matrix $P$ gets deformed to a larger matrix.
The general solution adds an extra layer of complexity (see \cite{Claude}) which we skip in this article
which aims to demonstrate the general ideas and not to prove the most general result.

In physical situations, one can often work with a nonzero cokernel in the scaling matrix $P$ without any deformation.
This happens when duplicate rows (leading to a nonzero cokernel in $P$) are only seen in the reduction of facets that have dropped out before by a scaling mismatch;
see Ex.\ \ref{exboxfa}.

In the rest of the section, we give examples for each of the scenarios.

\begin{ex}\label{ex5fa}
In Ex.\ \ref{ex5}, we encounter a nonzero cokernel because the first two rows of $P$ add up to the third row.
If we replace the factor $1/(x_1+t_1x_2^2)$ by $(x_1+t_1x_2^2)^{-1+a_4\epsilon}$, we obtain
\begin{align}\label{eqex5def}
\omega_{5'}=&\;\frac{x_1^{-1+a_1\epsilon}x_2^{-1+a_2\epsilon}(x_1+t_3x_2)^{a_3\epsilon}(x_1+t_1x_2^2)^{-1+a_4\epsilon}}{t_2x_2+1}\mathrm{d}x_1\wedge\mathrm{d}x_2,\nonumber\\
P_{5'}=&\left(\begin{array}{ccc}
a_1&1&0\\
a_1+a_2+a_3+a_4&1&1\\
2a_1+a_2+a_3+2a_4&2&1
\end{array}\right).
\end{align}
The cokernel is resolved and we recover the result for $I_5$ in the limit $a_4\to0$. There is no need to replace $1/(t_2x_2+1)$ by $(t_2x_2+1)^{-1+a_5\epsilon}$
because this factor does not contribute to singularities. We obtain

\begin{align}
\omega_{5'}^1=&\;\frac{x_2^{-1+a_2\epsilon}(t_3x_2)^{a_3\epsilon}(t_1x_2^2)^{-1+a_4\epsilon}}{t_2x_2+1}\mathrm{d}x_2,
&P_{5'}^1=&\left(\begin{array}{cc}
a_2+a_3+a_4&1\\
a_2+a_3+2a_4&1
\end{array}\right),\nonumber\\
\omega_{5'}^2=&\;\frac{x_1^{-1+a_1\epsilon}(x_1+t_3)^{a_3\epsilon}(x_1+\lambda t_1)^{-1+a_4\epsilon}}{\lambda(\lambda t_2+1)}\mathrm{d}x_1\Big|_{\lambda=0,{\mathrm{reg}}},
&P_{5'}^2=&\left(\begin{array}{cc}
a_1&1\\
a_1+a_4&1
\end{array}\right),\nonumber\\
\omega_{5'}^3=&\;\frac{x_1^{-1+a_1\epsilon}(\lambda x_1+t_3)^{a_3\epsilon}(x_1+t_1)^{-1+a_4\epsilon}}{\lambda^2(\lambda t_2+1)}\mathrm{d}x_1\Big|_{\lambda=0,{\mathrm{reg}}},
&P_{5'}^3=&\left(\begin{array}{cc}
a_1&1\\
-a_1-a_4&-1
\end{array}\right).
\end{align}

We evaluate the regularized limits $\lambda\to0$, yielding
\begin{align}
\omega_{5'}^2=&\;x_1^{-1+a_1\epsilon}(x_1+t_3)^{a_3\epsilon}x_1^{-1+a_4\epsilon}\Big((-1+a_4\epsilon)\frac{t_1}{x_1}-t_2\Big)\mathrm{d}x_1,\nonumber\\
\omega_{5'}^3=&\;x_1^{-1+a_1\epsilon}t_3^{a_3\epsilon}(x_1+t_1)^{-1+a_4\epsilon}\Big(\genfrac(){0pt}{}{a_3\epsilon}{2}\frac{x_1^2}{t_3^2}-a_3\epsilon\frac{x_1t_2}{t_3}+t_2^2\Big)\mathrm{d}x_1.
\end{align}
The pair of facets $\{1,2\}$ drops out. We obtain
\begin{equation}
\omega_{5'}^{1,3}=\omega_{5'}^{3,1}=t_1^{-1+a_4\epsilon}t_2^2t_3^{a_3\epsilon},\quad\omega_{5'}^{2,3}=\omega_{5'}^{3,2}=
\frac{t_3^{-2+a_3\epsilon}a_3\epsilon(t_1(a_3\epsilon-1)(a_4\epsilon-1)-2t_2t_3)}2,
\end{equation}
yielding
\begin{align}\label{eqex5faresa4}
I_{5'}=&\;I_{5',\mathrm{reg}}+
\frac{t_1^{-1+a_4\epsilon}t_3^{a_3\epsilon}}{a_1\epsilon}\int_{0,{\mathrm{reg}}}^\infty \frac{x_2^{-3+(a_2+a_3+2a_4)\epsilon}}{t_2x_2+1}\mathrm{d}x_2\nonumber\\
&+\,\frac1{(a_1+a_2+a_3+a_4)\epsilon}\int_{0,{\mathrm{reg}}}^\infty x_1^{-3+(a_1+a_4)\epsilon}(x_1+t_3)^{a_3\epsilon}((a_4\epsilon-1)t_1-t_2x_1)\mathrm{d}x_1\nonumber\\
&+\,\frac{t_3^{-2+a_3\epsilon}}{2(2a_1+a_2+a_3+2a_4)\epsilon}\int_{0,{\mathrm{reg}}}^\infty
x_1^{-1+a_1\epsilon}(x_1+t_1)^{-1+a_4\epsilon}(a_3\epsilon((a_3\epsilon-1)x_1^2-2t_2t_3x_1)+2t_2^2t_3^2)\mathrm{d}x_1\nonumber\\
&+\,\frac{t_1^{-1+a_4\epsilon}t_2^2t_3^{a_3\epsilon}}{a_1(2a_1+a_2+a_3+2a_4)\epsilon^2}+
\frac{t_3^{-2+a_3\epsilon}a_3\epsilon(t_1(a_3\epsilon-1)(a_4\epsilon-1)-2t_2t_3)}{2(a_1+a_2+a_3+a_4)(2a_1+a_2+a_3+2a_4)\epsilon^2}.
\end{align}
In this result, it is safe to take the limit $a_4=0$, providing the result for $I_5$,
\begin{align}\label{eqex5fares}
I_5=&\;I_{5,\mathrm{reg}}+
\frac{t_3^{a_3\epsilon}}{t_1a_1\epsilon}\int_{0,{\mathrm{reg}}}^\infty \frac{x_2^{-3+(a_2+a_3)\epsilon}}{t_2x_2+1}\mathrm{d}x_2
-\frac1{(a_1+a_2+a_3)\epsilon}\int_{0,{\mathrm{reg}}}^\infty x_1^{-3+a_1\epsilon}(x_1+t_3)^{a_3\epsilon}(t_1+t_2x_1)\mathrm{d}x_1\nonumber\\
&+\,\frac{t_3^{-2+a_3\epsilon}}{2(2a_1+a_2+a_3)\epsilon}\int_{0,{\mathrm{reg}}}^\infty
\frac{x_1^{-1+a_1\epsilon}(a_3\epsilon((a_3\epsilon-1)x_1^2-2t_2t_3x_1)+2t_2^2t_3^2)}{x_1+t_1}\mathrm{d}x_1\nonumber\\
&+\,\frac{t_2^2t_3^{a_3\epsilon}}{t_1a_1(2a_1+a_2+a_3)\epsilon^2}-\frac{t_3^{-2+a_3\epsilon}a_3\epsilon(t_1(a_3\epsilon-1)+2t_2t_3)}{2(a_1+a_2+a_3)(2a_1+a_2+a_3)\epsilon^2}.
\end{align}
\end{ex}

\begin{ex}\label{ex4fa}
We cannot regularize Ex.\ \ref{ex4} by generalizing scaling coefficients. Also the regulator $x_1^{\delta_1\epsilon}x_2^{\delta_2\epsilon}$ does not nullify the
cokernel; it only shifts the parameters $a_1,a_2$ by $\delta_1,\delta_2$ in the scaling matrix $P$ in \eqref{eqex4fib}.
The scaling matrix is regularized by the deformation
\begin{equation}\label{ex4reg}
\omega_4\mapsto\omega_{4'}=(x_1+x_2)^{\delta\epsilon}\omega_4.
\end{equation}
An explicit calculation shows that the deformation does not add singular facets to the Newton polytope.

With the regulator \eqref{ex4reg}, the lower left corner of the scaling matrix $P$ in \eqref{eqex4fib} becomes $\rho_{40}=a_1+a_2+a_3+\delta$ while
the other entries of $P$ are not affected. This resolves the cokernel of $P_4$. The system of facet reductions \eqref{ex4fibeq1} becomes

\begin{align}\label{ex4faceq1}
&\omega_{4'}^1=\frac{(x_1+x_2)^{\delta\epsilon}x_1^{-1+a_1\epsilon}x_2^{-1+a_2\epsilon}}{(x_1+1)(x_2+1)}\mathrm{d}x_1\wedge\mathrm{d}x_2,
&P_{4'}^1=&\left(\begin{array}{ccc}
a_2&0&1\\
a_1&1&0\\
a_1+a_2+\delta&1&1
\end{array}\right),
\nonumber\\
&\omega_{4'}^2=\frac{x_1^{-1+(a_1+\delta)\epsilon}(x_2+t_2)^{-1+a_2\epsilon}}{x_1+1}\mathrm{d}x_1\wedge\mathrm{d}x_2,
&P_{4'}^2=&\left(\begin{array}{ccc}
-a_2&0&-1\\
a_1-a_2&1&-1\\
a_1+\delta&1&0
\end{array}\right),
\nonumber\\
&\omega_{4'}^3=\frac{(x_1+t_1)^{-1+a_1\epsilon}x_2^{-1+(a_2+\delta)\epsilon}}{x_2+1}\mathrm{d}x_1\wedge\mathrm{d}x_2,
&P_{4'}^3=&\left(\begin{array}{ccc}
-a_1&-1&0\\
-a_1+a_2&-1&1\\
a_2+\delta&0&1
\end{array}\right),
\nonumber\\
&\omega_{4'}^4=(x_1+x_2)^{\delta\epsilon}(x_1+t_1)^{-1+a_1\epsilon}(x_2+t_2)^{-1+a_2\epsilon}\mathrm{d}x_1\wedge\mathrm{d}x_2,
&P_{4'}^4=&\left(\begin{array}{ccc}
-a_1-a_2-\delta&-1&-1\\
-a_1-\delta&-1&0\\
-a_2-\delta&0&-1
\end{array}\right).
\end{align}
We find that the pair of facets $\{2,3\}$ drops out as the scaling of the facet forms mismatch the corresponding entries in the reduced scaling matrices by $\delta$.
Hence, also the facets $\{1,2,3\}$ and $\{2,3,4\}$ are absent and the constant face form $1$ only gets contributions from $\{1,2,4\}$ and $\{1,3,4\}$.
Both contributions add up to
\begin{equation}\label{ex4const}
\frac{a_1+a_2+2a_3}{(a_1+a_2+a_3+\delta)(a_1+a_3)(a_2+a_3)a_3\epsilon^3}.
\end{equation}
In the limit $\delta=0$, we recover the constant term in \eqref{ex4fibeq5}.

The contribution from $\omega_{4'}^{1,4}=(x_1+1)^{\delta\epsilon}x_1^{-1+a_1\epsilon}\mathrm{d}x_1$ can be dropped in the limit $\delta=0$ because
it integrates to zero. We confirm that the limit $\delta=0$ reproduces \eqref{ex4fibeq5}.
\end{ex}

The decomposition of the facets $1,2,3,4$ into $1,2,4$ and $1,3,4$ in the above example is one of two possible `simplicial refinements' of the
cone given by $P_4$ in \eqref{eqex4fib} with the first column removed \cite{Salv}. The other refinement is $1,2,3$ and $2,3,4$ which equivalently leads to \eqref{ex4const}.

\begin{ex}\label{exboxfa}
From \eqref{eqbox}, we derive the scaling matrix of the planar onshell double box, $\ell=2$ in Ex.\ \ref{exbox},
\begin{align}\label{eqbox2}
\mathcal{U}_{\mathcal{B}^{(2)}}(x)=&\;x_1x_4 + x_1x_5 + x_1x_6 + x_1x_7 + x_2x_4 + x_2x_5 + x_2x_6 + x_2x_7\nonumber\\
&\quad+\,x_3x_4 + x_3x_5 + x_3x_6 + x_3x_7 + x_4x_5 + x_4x_6 + x_4x_7,\nonumber\\
\mathcal{F}_{\mathcal{B}^{(2)}}(x,t)=&\;x_1x_5x_6 + x_2x_3x_4 + x_2x_3x_5 + x_2x_3x_6 + x_2x_3x_7 + x_2x_4x_6 + x_2x_5x_6\nonumber\\
&\quad+\,x_3x_4x_5 + x_3x_5x_6 + x_4x_5x_6 + tx_1x_4x_7,\nonumber\\
\omega_{\mathcal{B}^{(2)}}=&\;\frac{{\mathcal{U}_{\mathcal{B}^{(2)}}(x)}^{1+3\epsilon}}{{\mathcal{F}_{\mathcal{B}^{(2)}}(x,t)}^{3+2\epsilon}}
\Bigg|_{x_7=1}\mathrm{d}x_1\wedge\mathrm{d}x_2\wedge\mathrm{d}x_3\wedge
\mathrm{d}x_4\wedge\mathrm{d}x_5\wedge\mathrm{d}x_6,\nonumber\\
P_{\mathcal{B}^{(2)}}=&\left(\begin{array}{ccccccc}
-1&1&1&1&1&0&1\\
-2&1&0&1&0&0&1\\
-1&1&1&1&1&1&0\\
-2&1&1&0&0&1&0\\
-1&-1&-1&0&0&0&0\\
-2&-1&-1&0&-1&-1&0\\
-1&-1&0&-1&0&0&0\\
-2&-1&0&-1&-1&0&-1
\end{array}\right).
\end{align}
The scaling matrix $P_{\mathcal{B}^{(2)}}$ has a nontrivial cokernel. After projecting onto the first four facets we have
\begin{equation}\label{eqbox21}
\omega^{1234}_{\mathcal{B}^{(2)}}=(tx_1+x_2+1)^{-3-2\epsilon}\mathrm{d}x_1\wedge\mathrm{d}x_2,\quad
P^{1234}_{\mathcal{B}^{(2)}}=\left(\begin{array}{ccc}
-1&-1&-1\\
-3&0&1\\
-1&-1&-1\\
-3&0&1
\end{array}\right)
\end{equation}
with a pair of duplicate rows leading to a two-dimensional cokernel.
The scaling coefficients in $P^{1234}_{\mathcal{B}^{(2)}}$ are $\rho^{1234}_{10}=\rho^{1234}_{30}=-1$ and $\rho^{1234}_{20}=\rho^{1234}_{40}=-3$
while the scaling exponents are $1+2\epsilon$ and $1$, respectively. All further reductions of $\omega^{1234}_{\mathcal{B}^{(2)}}$ drop out. The calculation
of the correction terms is not affected by the nonzero cokernel in $P^{1234}_{\mathcal{B}^{(2)}}$.

This pattern continues at higher loop orders and makes all box ladders ${\mathcal{B}^{(\ell)}}$ accessible to the facet method although their scaling matrices
$P_{\mathcal{B}^{(\ell)}}$ have nonzero cokernel for $\ell\geq2$. With {\texttt{\upshape HyperInt}} the double box can be calculated in $\approx 10$ seconds on a single core
to order $\epsilon^0$.
The calculation of the triple box takes some 1.5 hours on a single core (the calculations are much faster with the parametric integration tool used in \cite{QFTints}).
We confirm the results in \cite{Smir99} and \cite{Smir03}. See \cite{QFTints} for results up to five loops (to order $\epsilon^0$).

Beyond five loops, it is possible to calculate the list of correction terms for the ladder box. In total we obtain $2^{2\ell-2}(\ell+2)^2$
terms, some of which have identical integrands after renaming the integration variables to $x_1,x_2,\ldots$ (keeping the integration order).
The leading pole terms can be calculated with {\texttt{\upshape HyperInt}} up to six loops. Including the QFT prefactor
($\Gamma$ is Euler's gamma function and $\gamma=0.577\ldots$ is the Euler constant)
\begin{equation}\label{cBl}
c_\ell=\Gamma(\ell+1+\ell\epsilon)\mathrm{e}^{(\gamma+\log(t))\ell\epsilon},
\end{equation}
we conjecture (a proof is possible by deriving a formula for the highest pole correction terms)
\begin{equation}\label{Ball}
c_\ell I_{\mathcal{B}^{(\ell)}}=\frac{2^{2\ell}}{\ell!^2t\epsilon^{2\ell}}+\frac{(2\ell)!\log t}{\ell!^3(\ell-1)!t\epsilon^{2\ell-1}}+O(\epsilon^{-2\ell+2}).
\end{equation}
Conjectures for the normalized $\mathcal{B}^{(\ell)}$ up to order $\epsilon^{-2\ell+3}$ are in \cite{QFTints}.
\end{ex}

%%%%%%%%%%%%%%%%%%%%%%%%%%%%%%%%%%%%%%%%%%%%%%%%%%%%%%%%%%%%%%%%%%%%%%%%%%%%%%%%%%%%%%%%%%%%%%%%%%%%%%%%%%

\section{Conclusions and future directions}\label{sectconclusions}
We presented an easy, fast and efficient way to handle singularities in expansions of parametric integrals with a pole in the regulator $\epsilon$.
The idea is not to regularize the integrand (like IBP and subtraction methods) but to regularize the integral and to provide
a list of correction terms for missed pole contributions. The correction terms are surface integrals related to faces of the Newton polytope of the integrand.
They have coefficients with poles in $\epsilon$ where the pole order of the prefactor equals the codimension of the surface integral
(the reduction of the number of integrations).

The method has two variants via fibrations or facets. The fibration method is always possible but needs some computations while the facet method
is faster, providing the correction terms without computations but (as presented here) it is restricted to cases that avoid some exceptional configurations.

We explained both methods by going through examples. The application of the method to QFT calculations is in \cite{QFTints}.

It would be interesting to transfer the result from parametric space to momentum and position space. Such a formulation of regularized integration plus correction
terms could enable one to perform some Feynman integrals in integer dimensions while the regulator $\epsilon$ only
enters the prefactors of the correction terms (which have to be calculated in noninteger dimensions).
Such an approach to momentum or position space integration would be an alternative to the commonly used $R$ and $R^\ast$ operations.

The parametric integration by {\tt HyperInt} \cite{HyperInt} used to be a bottleneck
in terms of computation time and memory consumption. This bottleneck has largely been resolved by new AI-coded implementations with many improvements to
the original algorithm (see e.g.\ \cite{QFTints}). In particular, it is possible to calculate the planar onshell massless box ladders depicted in Fig.\ \ref{figbox} at
five loops to order $\epsilon^0$ (i.e.\ through eleven orders in $\epsilon$). The remaining obstacle is the restriction of parametric integration to
integrands that are linearly reducible \cite{BInt}. A direction of future research is to lift this restriction.

Another direction of future research would be to keep the parameter $\epsilon$ finite and extend parametric integration to handle the
Mellin twist by $\epsilon$. The Laurent expansion in $\epsilon$ can then be obtained after integration.

%%%%%%%%%%%%%%%%%%%%%%%%%%%%%%%%%%%%%%%%%%%%%%%%%%%%%%%%%%%%%%%%%%%%%%%%%%%%%%%%%%%%%%%%%%%%%%%%%%%%%%%%%%

\section*{Appendix: Maple implementation}
In this appendix, we present an implementation of the above algorithms in Maple.
The listing can be copied from the pdf file of the article and ported by AI into any other computer language.

\begin{ex}
Example \ref{ex1} runs with the following commands (if \texttt{\upshape HyperInt} can be loaded).

{\upshape
\begin{Verbatim}
read("ParamProcedures.mpl"):
F:=(x[1]+t[1]*x[2])^(-1+a[1]*epsilon)*x[2]^(-1+a[2]*epsilon)/(x[1]+1)/(x[2]+1);
L:=ParamListFibration(F,[x[1],x[2]],1/2);
#L:=ParamListFacet(F,[x[1],x[2]],1/2); with the same result
Res:=map(collect,ParamIntegrate(L,0),Hlog,factor);
\end{Verbatim}}

\noindent We have collected the result in \texttt{\upshape Hlog} to make it shorter, yielding

\begin{align*}
L:=\bigg[&\Big[1,\frac{(x_1+t_1x_2)^{-1+a_1\epsilon}x_2^{-1+a_2\epsilon}}{(x_1+1)(x_2+1)}, [x_1, x_2]\Big],
\Big[\frac1{a_2\epsilon},\frac{x_1^{-1+a_1\epsilon}}{x_1+1}, [x_1]\Big],\\
&\Big[\frac1{(a_1 + a_2)\epsilon}, (x_1+t_1)^{-1+a_1\epsilon}, [x_1]\Big],\Big[\frac1{(a_1 + a_2)a_2\epsilon^2}, 1, []\Big]\bigg]\\
Res:=&\;\frac{(-a_1+a_2t_1){\mathrm{Hlog}}(t_1, [0, 0])}{(t_1 + 1)(a_1 + a_2)}+\frac{(t_1a_1 + 2t_1a_2 + a_1 - a_2)\zeta[2]}{(t_1+1)a_2}
-\frac{{\mathrm{Hlog}}(t_1, [0])}{(a_1 + a_2)\epsilon} + \frac1{(a_1 + a_2)a_2\epsilon^2},
\end{align*}
where $\zeta[2]=\pi^2/6$ is the Riemann zeta function at 2.
\end{ex}
\vskip2ex

\noindent The Maple package \texttt{ParamProcedures.mpl}.
\vskip2ex

\begin{Verbatim}
#Improved factors for parametric integration.
paramfactors:=proc(x) local j1,j2,j3,y,z:
 j1,j2,j3:=op(factors(x)),0:
 while j2<>j3 do j2,j3:=map(y->`if`(type(y[1],`^`),[op(1,y[1]),op(2,y[1])*y[2]],
  `if`(type(y[1],`*`),op(map(z->[z,y[2]],[op(y[1])])),y)),j2),j2 end do:
 [j1,sort([seq([y,expand(add(`if`(z[1]=y,z[2],0),z=j2))],
  y={op(map2(op,1,j2))})])] end proc:

#Evaluates the list of factors F with variables vars at facet fa.
#With fourth argument true only the scaling is returned. With fourth argument c
#the result is [] if the coefficient of epsilon in the scaling is not c.
paramevalfacet:=proc(F,vars,fa) local j1,j2,j3,j4,t,y:
 j1:=subs([seq(vars[y]=t^fa[y]*vars[y],y=1..nops(vars))],vars[-1]=1,F):
 j2:=map(y->ldegree(y[1],t),j1):
 j3:=add(j2[y]*j1[y,2],y=1..nops(j2))+add(fa):
 j4:=subs(epsilon=0,j3):
 if j4>0 then return [] else j3:=normal(j3) end if:
 if nargs>3 and args[4]=true then [j3]
  elif nargs>3 and coeff(j3,epsilon)<>args[4] then []
  else [j3,paramfactors(coeftayl(mul(expand(j1[y,1]/t^j2[y])^j1[y,2],y=1..nops(j2)),
   t=0,-j4))] end if end proc:

#The list of singular faces of F with variables vars.
#The parameter k=1/2, 1, 2, 3, ... specifies how comprehensive the search for
#singularities should be.
#Exponent coefficients are replaced by parameters B, except for numerators with
#non-negative integer exponents (which may have coefficients of both signs).
#The result is [list of data for F, list of singular faces].
paramsingular:=proc(F,vars,k) local F1,j1,j2,j3,j4,j5,j6,y:
 F1,j1,j6:=paramfactors(F),[],[]:
 F1:=[F1[1],map(proc(y) if type(y[2],nonnegint) then y else
  j6:=[op(j6),B[nops(j6)+1]=coeff(y[2],epsilon)]:
  [y[1],subs(epsilon=0,y[2])+epsilon*B[nops(j6)]] end if end proc,F1[2]),j6]:
 for j2 from 1 to (2*k+1)^nops(vars)-1 do
  for j5 from 3-2*denom(k) to 1 by 2 do
   j3:=j5*subs([seq(k+y=-y,y=1..k)],convert(j2,base,(2*k+1))):
   if igcd(op(j3))>1 then next else j3:=[op(j3),0$(nops(vars)-nops(j3))] end if:
   j4:=paramevalfacet(F1[2],vars,j3,true):
   if j4<>[] then j1:=[op(j1),[j3,j4[1]]] end if end do end do:
 [F1,{op(j1)}] end proc:

#The singular facets of the list L from paramsingular (variables vars).
#Faces are lists of the faces of the factors (no expansion of the product).
paramsingularfacets:=proc(L,vars) local j1,j2,j3,j4,j5,sb,t,y,z:
 sb:=(a,b)->andmap(i->evalb(a[i] subset b[i]),[$1..nops(a)]):
 j1:=map(proc(y) local z: coeffs(expand(y[1]),vars,'z'): {z} end proc,L[1,2]):
 j2,j3:=linalg[rank]([[0$nops(vars)],seq(seq(map2(degree,z,vars)
  -map2(degree,y[1],vars),z=y),y=j1)]),{}:
 if j2<nops(vars) then
  printf("Newton polytope does not have full rank %a (rank = %a)\n",nops(vars),j2):
  return L end if:
 for j4 in L[2] do
  j5:=map(proc(y) local i,z:
   z:=subs([seq(vars[i]=t^j4[1,i]*vars[i],i=1..nops(vars))],y):
   map(coeff,z,t,min(map(degree,z,t))) minus {0} end proc,j1):
  if not ormap(y->sb(j5,y[2]),j3) then
   j3:=remove(y->sb(y[2],j5),j3) union {[j4,j5]} end if end do:
 [L[1],map2(op,1,j3)] end proc:

#The list of integrands in the list L from paramsingularfacets (variables vars).
#Uses the fibration method.
paramlistfibration:=proc(L,vars) local d1,j1,ti,v,y,T,singfa:
 singfa:=proc(x) local i1,i2,i3,i4,y:
  i1:=[]:
  for i2 in x[3] do
   if i2[-1]=0 then next else i3:=paramevalfacet(x[2],v,i2) end if:
   if i3=[] then next end if:
   i4:=map(y->subsop(-1=NULL,y-y[-1]/i2[-1]*i2),x[3] minus {i2})
    minus {[0$(nops(v)-1)]}:
   i1:=[op(i1),[abs(i2[-1])/coeff(i3[1],epsilon),op(i3[2]),
    i4 intersect map(op,paramsingularfacets([[op(i3[2]),[]],map(y->[y],i4)],
    subsop(-1=NULL,v))[2]),subs(v[-1]=NULL,x[4])]] end do:
  i1 end proc:
 j1,ti,v:=[[L[1,1],[seq([vars[y],delta[y]*epsilon],y=1..nops(vars)),
  op(subs(L[1,3],L[1,2]))],map2(op,1,L[2]),vars]],time(),vars:
 while nops(v)>0 do
  d1:=delta[nops(v)]:
  j1:=map(proc(y) local y1:op(map(proc(y1) local i1,i2,y2:try subs(d1=0,y1) catch:
   subsop(1=map(proc(y2) i2:=ldegree(denom(y2),d1):
    expand(convert(series(normal(y2*d1^i2),d1=0,i2+1),polynom)/d1^i2) end proc,
    y1[1]+i1)-i1,y1) end try end proc,
   [subsop(3=map(proc(y1) if y1[-1]=0 then subsop(-1=NULL,y1)
    else NULL end if end proc,y[3]),y),op(map(y1->
     [expand(y1[1]*y[1]*y1[2]),y1[3],y1[4],y1[5]],singfa(y)))])) end proc,j1):
  T:=table(sparse):
  for y in j1 do T[subsop(1=NULL,y)]:=T[subsop(1=NULL,y)]+y[1] end do:
  j1:=map(proc(y) local i1:i1:=normal(T[y]):
   if 0 in [i1,y[1]] then NULL else i1:=[i1,op(y)]:
    try subs(d1=0,i1) catch: i1 end try end if end proc,map(op,[indices(T)])):
  printf("variable %a: %a terms, %a seconds\n",v[-1],nops(j1),time()-ti):
  v:=subsop(-1=NULL,v) end do:
 sort(map(proc(y) local y1:[simplify(y[1])*epsilon^(nops(y[4])-nops(vars)),
  mul(map(y1->y1[1]^y1[2],y[2])),y[4]] end proc,j1),
  (y1,y2)->nops(y1[3])>=nops(y2[3])) end proc:

#The list of integrands in the list L from paramsingularfacets (variables vars).
#Uses the facet method. Non-simplicial cones are split into simplicial cones
#(regular triangulation with heights T^i for the facets i).
paramlistfacet:=proc(L,vars) local j1,j2,j3,j4,j5,j6,n,n0,x,ti,v,y,T:
 j1,n0,v,ti:=[[[L[1,1],L[1,2]],[seq([coeff(L[2,y,2],epsilon),op(L[2,y,1]),T^y],
  y=1..nops(L[2]))],vars,{}]],[0$(nops(vars)+2)],vars,time():
 while nops(v)>0 do
  j3,n:=table(),nops(v)+1:
  for x in j1 do
   for j2 from 1 to nops(x[2]) do
    if x[2,j2,n]=0 then next end if:
    j6:=ilcm(op(map(denom,x[2,j2,1..-2]))):
    j5:=paramevalfacet(x[1,2],v,j6*x[2,j2,2..-2],j6*x[2,j2,1]):
    if j5=[] or j5[2,1]=0 then next end if:
    j4:=map(y->y-y[n]/x[2,j2,n]*x[2,j2],x[2]):
    j6:=select(y->y[1..-2]=n0[1..-2] and y[-1]<>0,j4):
    if ormap(y->evalb(lcoeff(expand(y[-1]),T)<0),j6) then next end if:
    j5:=[[x[1,1]*j5[2,1]*abs(x[2,j2,n]),j5[2,2]],subs(map(y->y=n0,j6),j4),
     subs(v[-1]=NULL,x[3]),x[4] union {j2}]:
    if not assigned(j3[j5[4]]) then j3[j5[4]]:=j5 end if end do end do:
  j1:=[op(map(y->subsop(2=map(y1->`if`(y1[n]=0,y1,n0),y[2]),y),j1)),
   op(map(op,[entries(j3)]))]:
  printf("variable %a: %a terms, %a seconds\n",v[-1],nops(j1),time()-ti):
  v:=subsop(-1=NULL,v) end do:
 sort(subs(L[1,3],map(proc(y) local y1:
  [y[1,1]/mul(map(y1->coeff(L[2,y1,2],epsilon)*epsilon,[op(y[4])])),
   mul(map(y1->y1[1]^y1[2],y[1,2])),y[3],y[4]] end proc,j1)),
  (y1,y2)->nops(y1[3])>=nops(y2[3])) end proc:

#Relabels the integration variables to x[1], x[2], ... and collects equal integrands
#(use is optional). Integrands that depend on a variable x[i] only through a power
#of x[i] are deleted (they integrate to zero).
paramlistcollect:=proc(L) local j1,j2,T,ti,y:
 j1,T,ti:=map(proc(y) local i1,i2,y1:
  i1:=subs([seq(y[3,y1]=x[y1],y1=1..nops(y[3]))],y):
  i2:=`if`(type(i1[2],`*`),[op(i1[2])],[i1[2]]):
  if i1[2]=0 or ormap(y1->andmap(z->not depends(z,y1) or
   type(z,{identical(y1),identical(y1)^anything}),i2),i1[3]) then return NULL end if:
  i2:=mul(`if`(depends(y1,x),1,y1),y1=i2):
  [i1[1]*i2,i1[2]/i2,i1[3]] end proc,L),table(sparse),time():
 for j2 in j1 do T[j2[2],j2[3]]:=T[j2[2],j2[3]]+j2[1] end do:
 j1:=map(proc(y) local i1:i1:=normal(T[op(y)]):
  if i1=0 then NULL else [i1,op(y)] end if end proc,[indices(T)]):
 printf("reduced list: pole order %a, %a terms, %a seconds\n",
  nops(L[1,3])-nops(L[-1,3]),nops(j1),time()-ti):
 sort(sort(j1),(y1,y2)->nops(y1[3])>=nops(y2[3])) end proc:

#The parametric integral of the list L with parameters params to order epsilon^n.
#With option coeff, only the coefficient of order epsilon^n is calculated.
#If an optional last argument is a positive integer k,
#then every kth integration is reported.
paramintegrate:=proc(L,params,n) local j1,j2,j3,j4,d,k,ti:
 global _hyper_verbosity,_hyper_check_divergences:
 if nargs>3 and type(args[-1],posint) then k:=args[-1] else k:=1 end if:
 if not type(_hyper_verbosity,integer) then read("HyperInt.mpl") end if:
 j1,_hyper_verbosity,_hyper_check_divergences,ti:=0,0,false,time():
 for j2 from 1 to nops(L) do
  d:=-ldegree(denom(L[j2,1]),epsilon):
  if d>n then next else j3:=normal(L[j2,1]/epsilon^d)*L[j2,2] end if:
  if nargs>3 and args[4]='coeff' then
   j3,d:=coeftayl(j3,epsilon=0,n-d),0
   else j3:=convert(series(j3,epsilon=0,n-d+1),polynom) end if:
  j1:=j1+expand(fibrationBasis(hyperInt(j3,L[j2,3]),[op(params)])*epsilon^d):
  if j2 mod k=0 then printf("term %a of %a done: variables %a, %a seconds\n",
   j2,nops(L),L[j2,3],time()-ti) end if end do:
 if depends(j1,delta) then printf("Warning: divergent integral\n") end if:
 collect(j1,epsilon,normal) end proc:

#Shortcuts.
ParamListFibration:=proc(F,vars,k)
 paramlistcollect(paramlistfibration(
  paramsingularfacets(paramsingular(F,vars,k),vars),vars)) end proc:
ParamListFacet:=proc(F,vars,k)
 paramlistcollect(paramlistfacet(
  paramsingularfacets(paramsingular(F,vars,k),vars),vars)) end proc:
ParamIntegrate:=proc(L,n)
 paramintegrate(L,indets(L) minus {op(L[1,3]),epsilon},
  op(subsop(1=NULL,[args]))) end proc:

\end{Verbatim}

\end{document}